\documentclass[acmsmall,screen,nonacm]{acmart}

\AtBeginDocument{%
  }

\setcopyright{acmlicensed}
\copyrightyear{2018}
\acmYear{2018}
\acmDOI{XXXXXXX.XXXXXXX}

\acmJournal{JDS}
\acmVolume{37}
\acmNumber{4}
\acmArticle{111}
\acmMonth{8}

\usepackage{todonotes}
\usepackage{enumitem}
\usepackage{pgfplots}
\usepackage[capitalise,noabbrev]{cleveref}
\usepackage{xspace}
\crefname{equation}{Eq.}{Eqs.}
\crefname{figure}{Fig.}{Figs.}
\Crefname{figure}{Figure}{Figures}
\crefname{section}{Sec.}{Secs.}
\Crefname{section}{Section}{Sections}

\usepackage{listings}
\usepackage{xcolor}
\usepackage{tikz}
\usetikzlibrary{arrows.meta}

\definecolor{mznkeyword}{RGB}{0,0,160}
\definecolor{mznglobal}{RGB}{140,0,120}
\definecolor{mzncomment}{RGB}{110,110,110}
\definecolor{tourcolor}{RGB}{0,114,178}
\definecolor{slowcolor}{RGB}{213,94,0}

\lstdefinelanguage{MiniZinc}{
  morekeywords={int,var,array,of,constraint,solve,minimize,maximize,forall,in,sum,include,bool},
  morekeywords=[2]{circuit},
  sensitive=true,
  morecomment=[l]{\%},
  morestring=[b]",
}
\begin{document}

\bibliographystyle{plainurl}
\newcommand{\croc}{\textsc{croc}\xspace}
\newcommand{\atomic}[1]{\ensuremath{\left< #1 \right>}}
\newcommand{\set}[1]{\ensuremath{\left\{ #1 \right\}}}
\newcommand{\domain}{\ensuremath{\mathcal{D}}}
\newcommand{\variables}{X}
\newcommand{\constraints}{C}
\newcommand{\csp}{\mathcal{P}}
\newcommand{\scope}{\textit{scope}}
\newcommand{\assignment}{\theta}
\newcommand{\witness}{\phi}
\newcommand{\integers}{\mathbb{Z}}
\newcommand{\cardinality}[1]{\ensuremath{|#1|}}
\newcommand{\slack}{\mathit{hlslack}}
\newcommand{\lb}{\mathit{lb}}
\newcommand{\ub}{\mathit{ub}}
\newcommand{\tuple}[1]{(#1)}
\newcommand{\intersection}{\cap}
\newcommand{\supported}{\mathit{supported}}
\newcommand{\solutions}{\mathit{sols}}
\newcommand{\fixedpoint}{\mathit{FP}}
\newcommand{\boundsr}{\ensuremath{\mathit{bounds}_R}}
\newcommand{\boundsz}{\ensuremath{\mathit{bounds}_Z}}

\newcommand{\maarten}[1]{\textcolor{blue}{\textsc{Maarten:} #1}}
\newcommand{\emir}[1]{\textcolor{teal}{\textsc{Emir:} #1}}
\newcommand{\imko}[1]{\textcolor{cyan}{\textsc{Imko:} #1}}
\newcommand{\ignore}[1]{}
\newcommand{\pumpkin}{Pumpkin\xspace}

\title[Sound and Complete Proof Certification of Constraint Programming Solvers]
      {Sound and Complete Proof Certification\\ of Constraint Programming Solvers}

\begin{abstract}
Constraint programming (CP) solves combinatorial optimisation problems stated in a high-level modelling language, using solvers that combine search with constraint propagation. 
An error in a single component can lead a solver to claim incorrectly that a problem is infeasible or that a solution is optimal. 
Proof logging addresses this by requiring the solver to emit a proof of its claim, which an independent, formally verified checker validates.
However, all existing verified checkers for major combinatorial paradigms are proved sound, but not complete. The proofs they accept are defined solely by the checker's code, so a rejection does not imply that a proof is incorrect. 
Completeness requires a formal specification of which proofs a checker should accept, which is challenging for CP, since even reasoning about a single constraint is NP-hard for many constraints, so a checker inherently cannot accept every valid inference. Moreover, existing approaches for CP either slow solvers down considerably or support only some constraints and techniques, so certifying state-of-the-art CP solvers has remained out of reach. 
In contrast, we define the proof system formally and separately from the checker, over a formal semantics of FlatZinc, an established input format for CP solvers, and prove the checker both sound and complete with respect to it. 
Two key ideas underlie our approach. First, we introduce \emph{conflict rules}, which specify the inferences a propagator must make, independently of its algorithm, as conditions that can be decided efficiently. 
Second, we structure the checker in four layers: 1)~an abstract proof system states the claims and the properties each step must satisfy; 2)~a concrete proof system refines it using the concepts solvers reason with, namely integer variables and views; 3)~a checker specification states the verdict of a sound and complete checker for every input in terms of the concrete proof system; and 4)~a decision layer is proved to meet it. 
Conflict rules also enable a new guarantee, \emph{retention}: a propagator at a fixpoint missed no inference. 
Our checker, \croc{}, is the first for combinatorial solvers proved both sound and complete, and the first to support almost all techniques of two state-of-the-art CP solvers, Pumpkin and Huub. It also certifies the reductions of the presolver PaPILO on general integer programs, previously limited to binary programs. Experiments show that retention reveals defects in four of Pumpkin's propagators that no previous checker could detect, and that certifying state-of-the-art CP solvers is practical, i.e., checking takes about as long as solving, and proofs are smaller than those of previous approaches.
\end{abstract}

\author{Emir Demirovi\'{c}}
\correspondingauthor
\email{e.demirovic@tudelft.nl}
\affiliation{%
  \institution{Delft University of Technology}
  \country{Netherlands}
}

\author{Maarten Flippo}
\affiliation{%
  \institution{Delft University of Technology}
  \country{Netherlands}
}

\author{Imko Marijnissen}
\affiliation{%
  \institution{Delft University of Technology}
  \country{Netherlands}
}

\author{Cl\'{e}ment Pit-Claudel}
\affiliation{%
  \institution{EPFL}
  \country{Switzerland}
}

\renewcommand{\shortauthors}{\anon[Anonymous et al.]{Demirovi\'{c} et al.}}
\authorsaddresses{Corresponding author: Emir Demirovi\'{c}, e.demirovic@tudelft.nl}
\acmArticleType{Review}
\acmCodeLink{https://github.com/borisveytsman/acmart}
\acmDataLink{htps://zenodo.org/link}
\acmContributions{BT and GKMT designed the study; LT, VB, and AP
  conducted the experiments, BR, HC, CP and JS analyzed the results,
  JPK developed analytical predictions, all authors participated in
  writing the manuscript.}



\maketitle

\section{Introduction}

Constraint programming (CP)~\cite{cphandbook} is a paradigm for combinatorial satisfaction and optimisation problems, such as scheduling, timetabling and resource allocation. A problem is stated declaratively, as constraints over variables in a high-level modelling language, and a general-purpose solver searches for a solution, exploiting the structure of the constraints through propagators: specialised inference algorithms for individual constraints. CP solvers are developed in industry (e.g., Google~\cite{ortools}, IBM~\cite{CPoptimizer}) and academia, and are applied both in scientific research~\cite{distlerSemigroups10,geraultAES2020,saikaliMolecule2026} and in industrial applications~\cite{antuoriSolvingAgileEarth2025,bleukxModelingExplainingIndustrial2025,vandenHoutenFermentation2026}, where the correctness of their results is essential.

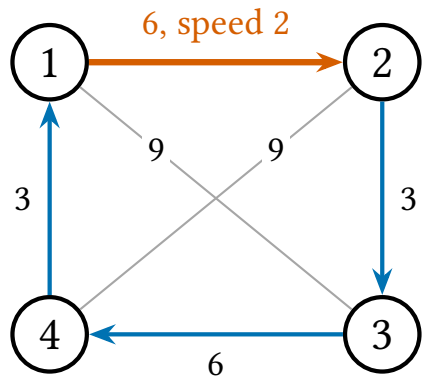
\begin{figure}[t]
  \centering
  \begin{minipage}[c]{0.56\linewidth}
\begin{lstlisting}
% distance[i, j] is the distance from node i to node j
array[1..n, 1..n] of int: distance;
int: battery_capacity;
% decision variable next[i] is the node visited after node i
array[1..n] of var 1..n: next;
% decision variable speed[i] is the speed leaving node i
array[1..n] of var 1..3: speed;
% ... variables "time" and "energy" are declared similarly ...
% the edges given by variables "next" form a Hamiltonian cycle
constraint circuit(next);
% constraints defining the variables "time" and "energy"
constraint forall(i in 1..n)(
  time[i] * speed[i] = distance[i, next[i]] /\
  energy[i] = (speed[i] + 1) * distance[i, next[i]]);
constraint sum(energy) <= battery_capacity;
solve minimize sum(time);
\end{lstlisting}
  \end{minipage}\hfill
  \begin{minipage}[c]{0.40\linewidth}
    \centering
    {\footnotesize
    \begin{tabular}{@{}l@{\quad}c@{\;\;}c@{\;\;}c@{\;\;}c@{}}
      $i$ & 1 & 2 & 3 & 4 \\ \hline
      \texttt{next[$i$]}   & 2 & 3 & 4 & 1 \\
      \texttt{speed[$i$]}  & {\color{slowcolor}2} & 3 & 3 & 3 \\
      \texttt{time[$i$]}   & 3 & 1 & 2 & 1 \\
      \texttt{energy[$i$]} & 18 & 12 & 24 & 12 \\
    \end{tabular}}
    \par\medskip
    \begin{tikzpicture}[
        nd/.style={circle, draw, thick, minimum size=14pt, inner sep=0pt, font=\small},
        road/.style={draw=black!35, thin},
        leg/.style={draw=tourcolor, thick, -{Stealth[length=5pt]}},
        slowleg/.style={draw=slowcolor, very thick, -{Stealth[length=5pt]}},
        lab/.style={font=\scriptsize, fill=white, inner sep=1pt},
      ]
      \node[nd] (s1) at (0,1.8)   {1};
      \node[nd] (s2) at (2.2,1.8) {2};
      \node[nd] (s3) at (2.2,0)   {3};
      \node[nd] (s4) at (0,0)     {4};

      \draw[road] (s1) -- node[lab, pos=0.28] {9} (s3);
      \draw[road] (s2) -- node[lab, pos=0.28] {9} (s4);

      \draw[slowleg] (s1) -- node[lab, above=2pt, text=slowcolor] {6, speed 2} (s2);
      \draw[leg]     (s2) -- node[lab, right=2pt] {3} (s3);
      \draw[leg]     (s3) -- node[lab, below=2pt] {6} (s4);
      \draw[leg]     (s4) -- node[lab, left=2pt]  {3} (s1);
    \end{tikzpicture}
  \end{minipage}
  \caption{A drone visits four nodes and returns to its origin, choosing a speed for each edge.
    \textbf{Left:} the MiniZinc model. \textbf{Right:} an instance with $n = 4$, the distances
    on the edges, and \texttt{battery\_capacity} $= 66$, with an optimal tour highlighted.
    Flying every edge at speed~3 would need energy~72, so one long edge is flown at speed~2
    and the others at speed~3, for a total time of~7.}
  \label{fig:drone}
\end{figure}

\Cref{fig:drone} shows an optimisation problem modelled in MiniZinc~\cite{minizinc}, a widely used modelling language. Even this small model combines four types of constraints: a constraint imposing a Hamiltonian cycle (\texttt{circuit}), nonlinear arithmetic (\texttt{time[i] * speed[i]}), an array lookup with a variable index (\texttt{distance[i, next[i]]}), and linear sums. A CP solver reasons with each type with a dedicated propagator, a specialised algorithm, and combines their inferences during search. After running a solver on the instance shown in \cref{fig:drone}, it may return the highlighted tour and claim it is optimal. The tour is easy to check, but its optimality depends on every inference made during the search: an error in a single propagator can lead the solver to claim that a suboptimal tour is optimal or that no tour exists when one does.

The correctness of CP solvers has been recognised as a concern within the community for decades (e.g., \cite{beldiceanuSustainableDevelopmentConstraint2014}), and despite considerable efforts to increase their reliability, providing formal guarantees in practice remains difficult. The main approach to formal correctness is certification (also known as \emph{proof logging}): alongside claims of feasibility, infeasibility, or optimality, the solver produces a \emph{proof} that supports its claim, which is then verified by an independent, ideally formally verified, \emph{proof checker}. Certification shifts trust from the solver to the checker, which is typically much simpler and amenable to formal verification, e.g., proof checkers have been formally verified for SAT~\cite{cakelpr,grat,lam}, pseudo-Boolean and MaxSAT~\cite{cakePB}, and mixed-integer programming~\cite{viprCakeML}.

Although the proof systems themselves may be complete (e.g., DRAT~\cite{Wetzler2014-Other}, LRAT~\cite{Cruz-Filipe2017-Other}, VeriPB~\cite{BGMN23Dominance} and DRCP~\cite{flippo_et_al:LIPIcs.CP.2024.11}), their verified checkers are proved only sound (every proof they accept establishes its claim), not complete (every claim derivable in the proof system has a proof the checker accepts). For example, CakePB~\cite{cakePB} rejects proofs that do not conform to its algorithm, Lammich's LRAT checker~\cite{lam} tests completeness only empirically, the correctness theorem of GRAT~\cite{grat} is also satisfied by a checker that always fails, and a recent verified checker for constraint programming~\cite{CP26drcp} lacks completeness by design.

The reason for the incompleteness is that proof formats are defined informally, so the proof system is in effect defined by the code of the checker. When such a checker rejects a proof, it is unclear whether the proof is incorrect or the checker covers only part of the intended proof system, e.g., DRAT checkers for SAT solving ignore the deletion of unit clauses, and thus accept a different class of proofs than the original definition of DRAT~\cite{rebolaPardoBiere2018twoflavors,altmanninger2020frying}.

Completeness is defined with respect to a proof system, a formal specification of the proofs a checker must accept, and defining one is particularly challenging for CP. A propagator reasons with the constraint to remove values from the \emph{domains} of variables, e.g., removing successors of a node in \cref{fig:drone} that cannot be part of any tour. Deciding which values can be removed is NP-hard for many constraints; for \texttt{circuit}, this corresponds to the NP-hard Hamiltonian cycle problem. Propagators therefore use weaker reasoning and only remove some of these values. While standard notions of propagation strength, domain and bounds consistency~\cite{cphandbook}, exist, they do not cover a large range of propagators used in practice.

Furthermore, transferring certification techniques to constraint programming has proven difficult due to the large variety of constraints and techniques. Gange et al.~\cite{Gange} formalise a checker for a specific solver and a subset of its techniques and constraints. Another line of work instruments solvers to produce proofs for a pseudo-Boolean representation of the problem~\cite{Gocht2022-Other}. Both approaches incur threefold to orders-of-magnitude slowdowns, require potentially prohibitive disk space for the proofs, and check proofs against their own representation of the problem. A multi-stage approach~\cite{flippo_et_al:LIPIcs.CP.2024.11} reduces this overhead by logging a proof sketch during solving and elaborating it afterwards into a full proof in DRCP, a format whose proofs refer to FlatZinc~\cite{flatzinc} models. A formally verified checker for DRCP exists~\cite{CP26drcp}, but it supports only a small set of constraints and techniques, and it trusts that its internal representation of a model preserves the model's meaning.

To summarise, existing verified checkers guarantee only soundness, not completeness. Moreover, existing approaches for CP either slow solvers down considerably or support only a small set of constraints and techniques, so no state-of-the-art CP solver can currently be certified with the full set of techniques it uses in competitions such as the annual MiniZinc Challenge~\cite{minizinc}.

To address these issues, we argue that a verified checker should be specified separately from its implementation: by a proof system, stated in high-level concepts over a formal semantics of the input language, and by a checker specification, which states its sound and complete claims with respect to the proof system. Given the expressivity of constraint programming and the variety of techniques its solvers use, completeness is as important as soundness: together they define precisely which proofs the checker accepts, which makes the checker easier to audit and makes explicit which reasoning can be certified. Stating the proof system in solver concepts, namely integer variables and propagators, also keeps proofs compact, eases adoption, and makes checking fast in practice.

Our main contribution is a checker for constraint programming proofs that is formally verified to be sound and complete with respect to a proof system stated in constraint programming concepts. There are two key ideas. First, we introduce \emph{conflict rules}: a precise specification of when a propagator detects a conflict, and a propagator is characterised by the conflict rule it enforces at every fixpoint, e.g., the conflict rule for \texttt{circuit} detects a conflict when the graph of possible successors is not strongly connected. This characterises the guarantees of the propagator independently of its algorithm, and provides the inference rules of the proof system, which constitute the majority of the proof steps in a practical proof. Conflict rules are a key part that makes completeness attainable: they replace the NP-hard question of which values can be removed with a condition that can be decided efficiently, and every other proof step is justified either by syntactic checks on the constraints involved, such as comparing normal forms, or by such inferences. Second, we structure the checker in four layers: 1)~an abstract proof system states what can be proven and the properties each proof step must satisfy; 2)~a concrete proof system refines it using the concepts solvers use, including integer variables; 3)~a checker specification states, in terms of the concrete proof system, the verdict of a sound and complete checker for every input; and 4)~a decision layer implements the checker and is proved to meet that specification.

Conflict rules also allow us to certify the behaviour of propagators, the key reasoning engines in constraint programming solvers. A solver can claim that a propagator has reached a fixpoint, and the checker verifies \emph{retention}: no further inference is possible according to the conflict rule. This detects propagators that miss inferences, and not only those that make incorrect inferences. No previous proof checker certifies such guarantees.

We implemented our checker, \croc, in Rocq~\cite{rocq-prover} and extracted it to OCaml. It supports all techniques used by Pumpkin~\cite{extended_nogoods,flippo_et_al:LIPIcs.CP.2024.11} and almost all used by Huub~\cite{huub}, two state-of-the-art constraint programming solvers, and it also verifies the reductions of the integer programming presolver PaPILO~\cite{papilo} on general integer programs, for which certified presolving was previously limited to binary programs and the general integer case described as considerably harder~\cite{cpaior24-presolving}. Our proofs are significantly smaller than those of previous approaches~\cite{CP26drcp,cpaior24-presolving}, and checking takes about as long as solving in most cases, making certification practical. The checker is also extensible: adding a conflict rule does not change the rest of the checker, and adding a constraint changes only a small part of it. Finally, retention checking revealed defects in Pumpkin's propagators that missed inferences, which soundness checks alone cannot detect.

We define a formal semantics of FlatZinc~\cite{flatzinc}, the lower-level language into which MiniZinc models such as the one in \cref{fig:drone} are compiled, and which is widely used by CP solvers. For each FlatZinc constraint, our semantics transcribes its reference definition from the MiniZinc standard library~\cite{minizinc}, so that it can be compared line by line with that source. All our guarantees hold with respect to this semantics; the shorter specification over which our proof system is stated is proved to agree with it. Apart from Rocq and OCaml, we trust only the lexer, the grammar and the driver that reports verdicts (\cref{sec:trusted_base}).

In summary, our contributions are:
\begin{itemize}
  \item The first approach to building proof checkers for combinatorial solvers that are formally verified to be both sound and complete: the proof system is defined separately from the checker, a concrete proof system refines an abstract one, and a checker specification states, in terms of the concrete proof system, the verdict of a sound and complete checker for every input, which verified decision procedures are proved to meet. We apply it to CP solving and, with the same proof system, to the presolving of integer programs (\cref{sec:proof_checker});
  \item \emph{Conflict rules}, which characterise the guarantees of propagators independently of their algorithms, and \emph{retention}, which certifies that a propagator missed no inference (\cref{sec:propagation_theory});
  \item A formal semantics of FlatZinc transcribed from the MiniZinc standard library, and a specification whose constraints range over integer expressions, e.g., \texttt{speed[i] + 1} in \cref{fig:drone}, as solvers reason about them, rather than only over variables, so that proofs need no auxiliary variables; the specification is proved to agree with the semantics (\cref{sec:proof_checker});
  \item \croc{}, which implements this approach and, for the first time, certifies almost all techniques of two state-of-the-art CP solvers (Pumpkin~\cite{extended_nogoods,flippo_et_al:LIPIcs.CP.2024.11} and Huub~\cite{huub}), as well as the reductions of the presolver PaPILO~\cite{papilo} on general integer programs, previously considered considerably harder than the binary case~\cite{cpaior24-presolving}. Certification is practical: checking takes about as long as solving, and proof logging adds only 15--30\% (\cref{sec:exp-cp}); proofs are smaller than those of previous approaches: less than half the size of DRCP-style proofs~\cite{flippo_et_al:LIPIcs.CP.2024.11} on a quarter of the instances and up to 97\% smaller, and 10 times smaller than VeriPB proofs of presolving~\cite{cpaior24-presolving} (\cref{sec:exp-domains,sec:exp-mip}); retention revealed defects in four of Pumpkin's propagators (\cref{sec:exp-retention}); and we demonstrate extensibility in \cref{sec:exp-case-study}.
\end{itemize}
\section{Preliminaries}
\label{section:preliminaries}

Let $\variables$ be a finite set of integer variables. An \emph{assignment} $\assignment : \variables \to \integers$ maps every variable to an integer. A \emph{constraint} $c$ is a predicate on assignments; we write $\assignment \models c$ if assignment $\assignment$ satisfies constraint $c$ and $\assignment \not\models c$ otherwise, and $\assignment \models \constraints$ if $\assignment$ satisfies every constraint in a set of constraints $\constraints$.

A \emph{domain} $D$ maps each variable $x$ to a set of values $D(x) \subseteq \integers$, and we write $\assignment \models D$ if $\assignment(x) \in D(x)$ for every variable $x$. In contrast to conventional definitions, we allow unbounded domains. A domain can be seen as a constraint: e.g., $x \in \set{1, 2, 3, 5}$ is represented by $x \geq 1 \land x \neq 4 \land x \leq 5$. Domains are thus a special type of constraint, with their own notation for convenience. A domain $D'$ is a \emph{restriction} of $D$, written $D' \subseteq D$, if $D'(x) \subseteq D(x)$ for every variable $x$. The domain $D[x \mapsto v]$ represents assigning value $v$ to variable $x$ in $D$, i.e., $D$ with $D(x)$ replaced by $\set{v}$, and $\solutions(D, c)$ denotes the set of assignments $\assignment$ with $\assignment \models D$ and $\assignment \models c$.

An \emph{objective function} $f$ maps assignments to integers. Without loss of generality, we assume that the objective is also represented as a variable $z \in \variables$, i.e., $f(\assignment) = \assignment(z)$.

A \emph{constraint satisfaction problem} (CSP) is a tuple $\tuple{\variables, D, \constraints}$ of variables, a domain and a set of constraints. A \emph{solution} is an assignment $\assignment$ with $\assignment \models D$ and $\assignment \models \constraints$, and the problem is \emph{infeasible} if it has no solution. A \emph{constraint optimisation problem} (COP) $\tuple{\variables, D, \constraints, f}$ additionally has an objective function $f$ to be minimised. A value $k$ is a \emph{lower bound} if $f(\assignment) \geq k$ for every solution $\assignment$, and a solution $\assignment^*$ is \emph{optimal} if $f(\assignment^*)$ is a lower bound. Maximisation is analogous, with upper bounds.

A \emph{propagator} for a constraint $c$ is conventionally defined as a function $P$ from domains to domains that only removes values, $P(D) \subseteq D$, and removes no solutions, $\solutions(P(D), c) = \solutions(D, c)$~\cite{schulteStuckey2008}. Solvers apply propagators until no more values are removed, i.e., until a \emph{fixpoint} $P(D) = D$ is reached. We refine this definition in \cref{sec:propagation_theory}. Constraint programming solvers based on lazy clause generation~\cite{LCG} record the reasoning of propagators as \emph{explanations}, which they use during solving as part of conflict analysis~\cite{CDCL}. Each removal is expressed as an atomic constraint, e.g., $\atomic{x \neq v}$ removes the value $v$ from the variable $x$, and $\atomic{x \geq v}$ removes all values below $v$. A propagator \emph{explains} a removal $a_n$ by a \emph{propagation explanation} $a_1 \land \dots \land a_{n-1} \implies a_n$, whose premises are atomic constraints that hold in the current domain, and a conflict by a \emph{conflict explanation} $a_1 \land \dots \land a_n \implies \bot$. A propagation explanation is equivalent to the conflict explanation $a_1 \land \dots \land a_{n-1} \land \neg a_n \implies \bot$. We call a constraint a \emph{nogood} if it takes the form of a conflict explanation.

\textbf{Example.} In the model of \cref{fig:drone} with $D(\mathit{next}_i) = \set{1, \dots, 4} \setminus \set{i}$, after the solver decides $\mathit{next}_1 = 2$, a propagator for \texttt{circuit} removes 1 from $D(\mathit{next}_2)$, since $\mathit{next}_2 = 1$ would close the sub-tour $1 \to 2 \to 1$. It explains this removal by $\atomic{\mathit{next}_1 = 2} \implies \atomic{\mathit{next}_2 \neq 1}$, i.e., by the nogood $\atomic{\mathit{next}_1 = 2} \land \atomic{\mathit{next}_2 = 1} \implies \bot$.\hfill$\triangleleft$

\emph{Reverse propagation} shows that a constraint is entailed by assuming that the constraint is violated and then propagating a given set of other constraints until a conflict is detected. It is used in proof checkers for SAT~\cite{rup}, pseudo-Boolean optimisation~\cite{BGMN23Dominance}, and constraint programming~\cite{flippo_et_al:LIPIcs.CP.2024.11}; we use it to derive nogoods, where assuming a nogood is violated means starting from the domain described by its atomic constraints.

A \emph{claim} about a constraint satisfaction or optimisation problem is one of the following statements: an assignment $\assignment$ is a solution; the problem is infeasible; a value $k$ is a lower bound; a solution $\assignment^*$ is optimal; or another problem is equisatisfiable with it (both or neither have a solution) or equioptimal (equisatisfiable, with the same optimal value if one exists). The last claim certifies presolving, which transforms a problem into a simpler one, possibly over different variables.

\section{Conflict Rules and Propagators}
\label{sec:propagation_theory}

We formalise the guarantees of propagators at a fixpoint. This allows us to certify that a propagator neither made an incorrect inference nor missed one it is designed to make. The first error leads to incorrect results, the second to reduced performance and misleading empirical conclusions.

We introduce a new notion of a \emph{conflict rule}, which characterises the conditions under which a propagator is expected to detect a conflict with respect to a given constraint. The main point is that while deciding whether a constraint has a solution within the current domains is NP-hard in general, a conflict rule specifies the reasoning used by the propagator and can be decided efficiently.

\subsection{Conflict Rules}
\label{sec:conflict_rules}

A \textbf{conflict rule} $R$ for a constraint $c$ is a predicate on domains, where $R(D)$ states that $R$ detects a conflict on domain $D$. It must satisfy two properties:
\begin{enumerate}
    \item \emph{Soundness}: a domain on which a conflict is detected has no solutions for constraint $c$.    
        \begin{equation}    
            \label{def:conflict_rule:prop1}
            \forall D : R(D) \implies \solutions(D, c) = \emptyset.
        \end{equation}
    \item \emph{Monotonicity}: any restriction of the domain would also be classified as a conflict.
        \begin{equation}    
            \label{def:conflict_rule:prop2}
            \forall D, D' : R(D) \land D' \subseteq D \implies R(D').
        \end{equation}
\end{enumerate}

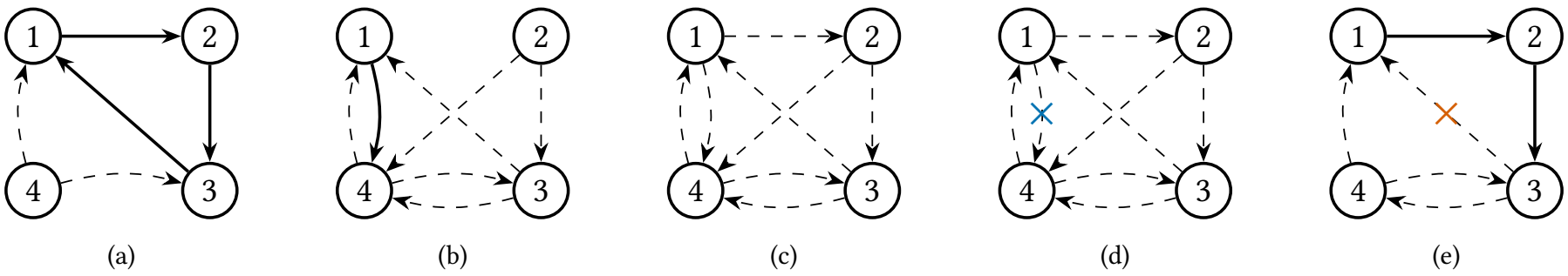
\begin{figure}[t]
  \centering
  \resizebox{0.85\linewidth}{!}{%
  \begin{tikzpicture}[
      nd/.style={circle, draw, thick, minimum size=14pt, inner sep=0pt, font=\small},
      e/.style={-{Stealth[length=5pt]}, thick},
      pe/.style={-{Stealth[length=5pt]}, dashed},
    ]
    \begin{scope}[xshift=0cm]
      \node[nd] (a1) at (0,1.4) {1}; \node[nd] (a2) at (1.6,1.4) {2};
      \node[nd] (a3) at (1.6,0) {3}; \node[nd] (a4) at (0,0) {4};
      \draw[e]  (a1) -- (a2); \draw[e] (a2) -- (a3); \draw[e] (a3) -- (a1);
      \draw[pe] (a4) to[bend left=15] (a1); \draw[pe] (a4) to[bend left=15] (a3);
      \node[font=\scriptsize] at (0.8,-0.6) {(a)};
    \end{scope}
    \begin{scope}[xshift=3cm]
      \node[nd] (b1) at (0,1.4) {1}; \node[nd] (b2) at (1.6,1.4) {2};
      \node[nd] (b3) at (1.6,0) {3}; \node[nd] (b4) at (0,0) {4};
      \draw[e]  (b1) to[bend left=15] (b4);
      \draw[pe] (b2) -- (b3); \draw[pe] (b2) -- (b4);
      \draw[pe] (b3) -- (b1); \draw[pe] (b3) to[bend left=15] (b4);
      \draw[pe] (b4) to[bend left=15] (b1); \draw[pe] (b4) to[bend left=15] (b3);
      \node[font=\scriptsize] at (0.8,-0.6) {(b)};
    \end{scope}
    \begin{scope}[xshift=6cm]
      \node[nd] (c1) at (0,1.4) {1}; \node[nd] (c2) at (1.6,1.4) {2};
      \node[nd] (c3) at (1.6,0) {3}; \node[nd] (c4) at (0,0) {4};
      \draw[pe] (c1) -- (c2); \draw[pe] (c1) to[bend left=15] (c4);
      \draw[pe] (c2) -- (c3); \draw[pe] (c2) -- (c4);
      \draw[pe] (c3) -- (c1); \draw[pe] (c3) to[bend left=15] (c4);
      \draw[pe] (c4) to[bend left=15] (c1); \draw[pe] (c4) to[bend left=15] (c3);
      \node[font=\scriptsize] at (0.8,-0.6) {(c)};
    \end{scope}
    \begin{scope}[xshift=9cm]
      \node[nd] (d1) at (0,1.4) {1}; \node[nd] (d2) at (1.6,1.4) {2};
      \node[nd] (d3) at (1.6,0) {3}; \node[nd] (d4) at (0,0) {4};
      \draw[pe] (d1) -- (d2); \draw[pe] (d1) to[bend left=15] node[midway, inner sep=0pt, text=tourcolor, font=\large\bfseries] {$\times$} (d4);
      \draw[pe] (d2) -- (d3); \draw[pe] (d2) -- (d4);
      \draw[pe] (d3) -- (d1); \draw[pe] (d3) to[bend left=15] (d4);
      \draw[pe] (d4) to[bend left=15] (d1); \draw[pe] (d4) to[bend left=15] (d3);
      \node[font=\scriptsize] at (0.8,-0.6) {(d)};
    \end{scope}
    \begin{scope}[xshift=12cm]
      \node[nd] (e1) at (0,1.4) {1}; \node[nd] (e2) at (1.6,1.4) {2};
      \node[nd] (e3) at (1.6,0) {3}; \node[nd] (e4) at (0,0) {4};
      \draw[e]  (e1) -- (e2); \draw[e] (e2) -- (e3);
      \draw[pe] (e3) -- node[midway, inner sep=0pt, text=slowcolor, font=\large\bfseries] {$\times$} (e1); \draw[pe] (e3) to[bend left=15] (e4);
      \draw[pe] (e4) to[bend left=15] (e1); \draw[pe] (e4) to[bend left=15] (e3);
      \node[font=\scriptsize] at (0.8,-0.6) {(e)};
    \end{scope}
  \end{tikzpicture}}
  \caption{Domains of the \texttt{circuit} constraint as graphs $G(D)$: an edge $(i, j)$ represents the value $j$ in $D(\mathit{next}_i)$. Solid edges are values of assigned variables, dashed edges of unassigned ones. \textbf{(a)}~Both rules detect a conflict: cycle detection, since the assigned edges form the cycle $1 \to 2 \to 3 \to 1$, which does not visit node 4; and connectivity, since node 4 cannot be reached from the other nodes. \textbf{(b)}~Only the connectivity rule detects a conflict, since node 2 cannot be reached from the other nodes. \textbf{(c)}~Neither rule detects a conflict. \textbf{(d)}~Retention for the connectivity rule requires removing $1 \to 4$, since assigning it leads to the conflict in graph (b); retention for cycle detection does not, since no cycle is assigned. \textbf{(e)}~After assigning $\mathit{next}_1 = 2$ and $\mathit{next}_2 = 3$, retention for both rules requires removing $3 \to 1$, since assigning it leads to the conflict in graph (a).}
  \label{fig:conflict-rule}
\end{figure}

\textbf{Example.} For the \texttt{circuit} constraint, let $G(D)$ be the \emph{covering graph} with an edge $(i, j)$ if $j \in D(\mathit{next}_i)$. We consider two conflict rules: \emph{cycle detection}~\cite{caseau1997} detects a conflict if the assigned variables form a cycle that does not visit every node, and \emph{connectivity} detects a conflict if $G(D)$ is not strongly connected (\cref{sec:exp-case-study} gives its definition in Rocq). Both rules are sound, and they are monotone since restricting the domain only removes edges from $G(D)$. Connectivity subsumes cycle detection, but not conversely: in \cref{fig:conflict-rule}(b), node 2 cannot be reached from the other nodes, so connectivity detects a conflict, but no cycle is assigned. In (a), both rules detect a conflict, and in (c) no conflicts are detected by the rules.\hfill$\triangleleft$

\subsection{Propagators and Retention}
\label{sec:retention}

Our key insight is that conflict rules can be used to define the behaviour of propagators at a \emph{fixpoint}. The idea is to view propagation as removing values from the domain that, when assigned, would be recognised as conflicts by the conflict rule. 

Formally, a \textbf{propagator} for a conflict rule $R$ is a function $P$ from domains to domains that satisfies the following three properties (note that the constraint is implicitly given through conflict rule $R$):
\begin{enumerate}
    \item \emph{Contraction}: the propagator only removes values.
        \begin{equation}
            \label{def:propagators:prop1}
            \forall D : P(D) \subseteq D.
        \end{equation}
        
    \item \emph{Justification}: each removed value is detected as a conflict by the conflict rule on the domain at the time of removal. For a domain $D$, let $(x^1, v^1), \dots, (x^k, v^k)$ be an ordering of the values that propagator $P$ removes from domain $D$, let $D_0 = D$, and let $D_i$ be $D_{i-1}$ with $v^i$ removed from $D_{i-1}(x^i)$. Then, for every domain $D$, at least one such
    ordering satisfies:
        \begin{equation}
            \label{def:justification}
            \forall i \leq k : R(D_{i-1}[x^i \mapsto v^i]).
        \end{equation}
        
    \item \emph{Retention}: each conflict rule $R$ specifies a set of \emph{retention values} $V_R(D) \subseteq \set{(x, v) \mid v \in D(x)}$. A domain $D$ retains its retention values $V_R(D)$ under conflict rule $R$ if assigning any single one of them does not lead to a conflict:
        \begin{equation}
            \label{def:retention}
            \mathit{retains}(R, D) \iff \forall (x, v) \in V_R(D) : \neg R(D[x \mapsto v]).
        \end{equation}
    A propagator $P$ satisfies retention if every fixpoint retains its retention values:
        \begin{equation}
            \label{def:propagators:prop2}
            \forall D : P(D) = D \implies \mathit{retains}(R, D).
        \end{equation}    
\end{enumerate}

Common choices of retention values are all values, $V_R(D) = \set{(x, v) \mid v \in D(x)}$, or only the bounds, $V_R(D) = \set{(x, v) \mid v \in \set{\min D(x), \max D(x)}}$. Retention thus generalises the classical notions of consistency. For the exact conflict rule, which detects a conflict precisely when $\solutions(D, c) = \emptyset$, retention with all values is domain consistency~\cite{cphandbook}, and retention with only the bounds is bounds(D) consistency; bounds(Z) and bounds(R) consistency~\cite{choiFiniteDomainBounds2006} arise in the same way from the rules that consider integer or real solutions within the bounds of $D$. Weaker conflict rules, such as cycle detection for \texttt{circuit}, give weaker guarantees that these notions cannot express.

\textbf{Example.} Both rules for \texttt{circuit} use all values as retention values. The domain in \cref{fig:conflict-rule}(c) retains its retention values for cycle detection, but not for connectivity: assigning $\mathit{next}_1 = 4$ leads to the conflict in graph (b), so a propagator for connectivity must remove 4 from $D(\mathit{next}_1)$, as shown in graph (d). Retention thus distinguishes propagators of different strength for the same constraint. After assigning $\mathit{next}_1 = 2$ and $\mathit{next}_2 = 3$, both rules require removing 1 from $D(\mathit{next}_3)$, since assigning it leads to the conflict in graph (a), as shown in graph (e). Retention for cycle detection is precisely the guarantee of the classic NoCycle propagator~\cite{caseau1997}.\hfill$\triangleleft$

A propagator may be associated with several conflict rules $R_1, \dots, R_m$. Their disjunction is again a conflict rule, and the definition applies to it unchanged.

The conventional definition of a propagator (\cref{section:preliminaries}) specifies which values it may remove, but not which values it \emph{must} remove, so only its soundness can be verified. A concrete propagator is specified by its algorithm, which can be formally verified only with substantial effort.

In contrast, our novel retention property specifies exactly which values a propagator keeps in the domain: at a fixpoint, a retention value remains in the domain if and only if its assignment is not detected as a conflict by the conflict rule.

The behaviour of a propagator is thus defined by its conflict rule rather than by its algorithm. This is a distinct advantage of our viewpoint, as conflict rules are much simpler than their corresponding propagation algorithms, yet remain precise. This makes the intended behaviour of a propagator easier to understand and simplifies its verification without weakening its guarantees (Section~\ref{sec:rule_checkers}).

Propagators whose fixpoint behaviour is not uniquely determined by the domain, such as randomised propagators or the SCC-based circuit propagator~\cite{circuitLCG}, fall outside our definitions. Their inferences can still be checked against a conflict rule, but retention depends on their specific algorithm and thus cannot be determined by any algorithm-independent specification. Certifying their retention therefore requires verifying the algorithm itself. However, such propagators are uncommon: the vast majority of propagators used in practice have a fixpoint uniquely determined by the domain and can be precisely characterised by our conflict rules.

\subsection{Checking Propagators Using Conflict Rules}
\label{sec:rule_checkers}

To certify that a propagator behaves according to its conflict rule, we define two checkers:
\begin{enumerate}
    \item \emph{Inference checker}: verifies justification (\cref{def:justification}), i.e., each value removed was justified. This detects propagators that remove more values than they should. Inference checkers have recently been defined with respect to a constraint~\cite{CP26drcp}; the key difference is that we define them with respect to a conflict rule, which makes complete checking possible (see below).
    
    \item \emph{Retention checker}: verifies retention (\cref{def:propagators:prop2}), i.e., at a fixpoint, the propagator has removed every value according to its conflict rule. This verifies that the fixpoint behaviour of the propagator matches its specification. This is the first approach to certify that a propagator did not \emph{miss} an inference.
\end{enumerate}

Although propagators vary greatly in their techniques and complexity, both checkers treat them uniformly: each propagator is checked against its conflict rule, not its algorithm.

\subsubsection{Inference Checkers}

Our inference checker uses the explanations that propagators already produce (\cref{section:preliminaries}) as certificates for propagation. Since every propagation explanation is equivalent to a conflict explanation, we only consider conflict explanations.

A distinguishing feature of our approach is how we define the correctness of an explanation. Conventionally, explanations produced by a propagator are (implicitly) assumed to be entailed by its constraint. This is also the approach used to formally verify the soundness of explanations \cite{CP26drcp}, since completeness with respect to a constraint is not feasible in general (see below). We refine this property by linking explanations to their \emph{conflict rule} rather than to the constraint. 

The premises of a conflict explanation $E$ describe a domain $D(E)$, which the explanation states to be a conflict; e.g., $\atomic{x \geq 5} \land \atomic{x \neq 8} \implies \bot$ states that the domain in which $x$ is at least 5 and not 8 is a conflict. An explanation $E$ is \emph{correct} for conflict rule $R$ if $R$ detects a conflict on $D(E)$: 
\begin{equation}
    \label{def:correct_explanation}
    \mathit{correct}(E, R) \iff R(D(E)).
\end{equation}
By soundness of the conflict rule, correct explanations are entailed by the constraint.

Checking every explanation of a propagator therefore verifies our justification (\cref{def:justification}) property. Crucially, checking explanations \emph{against the conflict rule} allows us to define both \emph{soundness} and \emph{completeness} of an inference checker. An inference checker that is complete with respect to the constraint would have to decide whether the constraint entails a given explanation, which is coNP-hard in general, whereas the conflict rule can be decided efficiently.

Both verdicts of our inference checker therefore have a precise meaning: an accepted explanation follows from the conflict rule, and a rejected explanation does not. A rejection does not necessarily mean that the explanation is unsound, but that the propagator inferred something its conflict rule does not justify. A checker that is only sound with respect to the constraint~\cite{CP26drcp} leaves a rejection open: the explanation may be unsound, the checker may be implemented incorrectly, or the explanation may be sound but require reasoning that the checker does not support.

\textbf{Example.} Consider the propagation in \cref{fig:conflict-rule}(e), which removes 1 from $D(\mathit{next}_3)$ with the conflict explanation $\atomic{\mathit{next}_1 = 2} \land \atomic{\mathit{next}_2 = 3} \land \atomic{\mathit{next}_3 = 1} \implies \bot$. Its domain $D(E)$ is represented by \cref{fig:conflict-rule}(a), on which both cycle detection and connectivity detect a conflict, so the explanation is accepted for either rule. In contrast, the propagation in \cref{fig:conflict-rule}(d) has the explanation $\atomic{\mathit{next}_3 \neq 2} \land \atomic{\mathit{next}_4 \neq 2} \land \atomic{\mathit{next}_1 = 4} \implies \bot$, whose domain is \cref{fig:conflict-rule}(b), which is accepted by connectivity but rejected by cycle detection.\hfill$\triangleleft$

\subsubsection{Retention Checkers}

Given a domain on which a propagator claims to have reached a fixpoint, the retention checker verifies that the domain retains its retention values $V_R(D)$.

Checking \cref{def:retention} directly would require assigning every retention value of every variable and deciding the conflict rule for each. Instead, retention may be decided by a simpler condition that is proved equivalent to it, and, to speed up checking in practice, the propagator may supply a certificate. Both are specific to each conflict rule.

Every retention checker is proved sound and complete: given a suitable certificate, it accepts a domain if and only if the domain retains its retention values.

\textbf{Example.} A fixpoint claim for connectivity on graph (c) of \cref{fig:conflict-rule} is rejected, since assigning $\mathit{next}_1 = 4$ leads to the conflict in graph (b); the same claim for cycle detection is accepted.\hfill$\triangleleft$
\section{A Sound and Complete Checker}
\label{sec:proof_checker}

Existing verified proof checkers are proved sound: every proof they accept establishes its claim, such as the infeasibility of the problem. The set of proofs they accept, however, is defined only implicitly by their implementation.

In contrast, we make a clear separation between the proof system and the checker. We formally define the proof system, i.e., which derivations are valid, and prove that the checker accepts only valid derivations (soundness) and accepts a proof of every valid derivation (completeness).

Our proof system natively reasons over integer variables and domains. Solvers can therefore log their reasoning steps directly, without converting them into a lower-level encoding such as pseudo-Boolean or propositional constraints, keeping proofs compact and allowing the checker to reason in the same way as the solvers.

In addition to the proofs, our checker certifies retention (\cref{def:propagators:prop2}) to detect missed propagator inferences. It further verifies solutions against the specification and optimality by showing that a solution equals its lower bound, for which a proof exists.

Our framework consists of three layers, each refining the previous one. We first give an overview of the layers and state our main result (\cref{sec:overview}), then present the abstract, concrete and decision layers in turn (\cref{sec:abstract,sec:concrete,sec:decision}), and conclude with the trusted base (\cref{sec:trusted_base}).

\subsection{Overview and Main Result}
\label{sec:overview}

Our framework consists of a formal semantics of FlatZinc, a specification of constraint problems over integer expressions, and four layers.
\begin{itemize}
    \item Our \emph{FlatZinc semantics} transcribes the definition of each FlatZinc constraint in the MiniZinc standard library~\cite{minizinc}, so that the two can be compared line by line (example in \cref{app:fzn-cumulative}).

    \item Our \emph{specification} defines constraint problems whose constraints range over integer expressions rather than only variables, as CP solvers reason about them, e.g., through views such as \texttt{speed[i] + 1} in \cref{fig:drone}; proofs therefore need no auxiliary variables. It is proved to agree with the FlatZinc semantics on every model the checker accepts (\cref{sec:spec}).

    \item The \emph{abstract layer} defines a proof as a sequence of steps, each satisfying one of four properties, and proves that every such proof establishes its claim.

    \item The \emph{concrete layer} refines the abstract layer with the specific steps of our proof system, including inferences justified by conflict rules, and proves that each step satisfies its abstract property; it thereby defines which derivations are valid.

    \item The \emph{checker specification} states, in terms of the concrete layer, the verdict of a sound and complete checker for every input: a proof is accepted exactly when its steps form a derivation of the concrete proof system that establishes its claims.

    \item The \emph{decision layer} is the checker: executable code, extracted to OCaml, that is proved to meet the checker specification.
\end{itemize}

For soundness, the FlatZinc semantics and the code that reads the input are trusted (\cref{sec:trusted_base}): the claims the checker establishes hold for the FlatZinc model, and every layer is verified against the layer above it. For completeness, the checker specification is the reference: it states which inputs the checker must accept, in terms of the concrete layer, which consists only of definitions, one per step or conflict rule, and can be audited independently of the checker.

Our main result is that the checker is sound and complete: every claim it accepts holds, and every claim derivable in the concrete proof system, whose inferences use the conflict rules defined in \croc{}, has a proof that the checker accepts (\cref{thm:main}).

Soundness and completeness are established compositionally, following the layers: the abstract layer proves that steps satisfying the abstract properties establish their claims; the concrete layer refines it, as each concrete step is proved to satisfy one of these properties; the checker specification states, in terms of the concrete layer, the verdict of a sound and complete checker for every input; and the decision layer is proved to meet it, as each conflict rule and each concrete step comes with a decision procedure proved equivalent to its definition. The guarantees of the whole checker follow by induction over the steps of a proof. 

Since CP solvers support many constraints and new ones are continually developed, these guarantees hold for every set of conflict rules: supporting a new constraint requires only its conflict rules and their decision procedures, and leaves the rest of the checker and its proofs unchanged. The choice of rules thus determines the proof system, and the checker is complete with respect to whichever rules are chosen; soundness, in contrast, holds for every choice, since every conflict rule is proved sound, so no choice of rules can make the checker accept a claim that does not hold.

\subsection{Specification}
\label{sec:spec}

We give a formal semantics to a large part of FlatZinc~\cite{flatzinc}. MiniZinc documents its constraints in natural language and defines each of them in its standard library~\cite{minizinc_handbook}, mostly by a decomposition into simpler constraints. Our \emph{FlatZinc semantics} transcribes these definitions, one per constraint, so that it can be compared line by line with MiniZinc's source. Partial operations are interpreted relationally~\cite{frischStuckey2009}: e.g., \texttt{int\_div}$(a, b, c)$, which states $c = a / b$, holds only if $b \neq 0$.

Our proof system is stated over our own \emph{specification} of constraint problems, whose constraints take \emph{expressions} as arguments rather than variables: an expression is an affine view $a x + b$ of a variable $x$, a constant, or an indicator $a \cdot \atomic{\ell} + b$ of an atomic constraint $\ell$, which takes the value $a + b$ if $\ell$ holds and $b$ otherwise. Solvers reason natively about such expressions: views~\cite{views} let a propagator operate on, e.g., \texttt{speed[i] + 1} in \cref{fig:drone} without an auxiliary variable, and presolving replaces variables by views of others. Our proofs operate on them directly (\cref{app:spec-core} gives the core definitions and expressions in Rocq). The specification is proved to agree with the FlatZinc semantics on every model the checker accepts; the checker rejects the few corner cases in which the two differ, e.g., a \texttt{circuit} with a single node.

We structure the specification so that it can be understood in independent parts. The concepts that constraints refer to, such as graphs, schedules and automata, are defined mathematically, without reference to variables. Each constraint then only states how an assignment describes an instance of such a concept, and which property the instance must have; e.g., the \texttt{circuit} constraint states that the successor variables describe a graph and that this graph has a Hamiltonian cycle (\cref{app:circuit}). A reader can thus check that the definition of a Hamiltonian cycle is the standard one and, separately, that the successor variables describe the intended graph. In MiniZinc's decompositions, in contrast, the concept and its encoding into variables are intertwined. The two definitions thus serve different purposes: the FlatZinc semantics is faithful to MiniZinc by construction, and the specification is easy to understand; the proof that they agree provides both.

\subsection{Abstract Layer}
\label{sec:abstract}

The abstract layer starts from an initial \emph{state}. A step is an operation that transforms the state. A derivation is a sequence of steps, and proving a claim corresponds to reaching a given state from the initial state. We discuss each point in more detail.

\begin{definition}[State]
A \emph{state} $S = \tuple{C, C_0, C_{\mathit{core}}, b, \preceq}$ consists of five state variables, namely, the current constraints $C$, the original problem constraints $C_0$, the core constraints $C_{\mathit{core}}$, an optional assumed objective bound $b \in \integers \cup \set{+\infty}$, and a well-founded preorder $\preceq$ on assignments.
\end{definition}

The \emph{initial state} for a problem with constraints $C_0$ is $S_0 = \tuple{C_0, C_0, C_0, +\infty, \preceq_0}$, where $\preceq_0$ is a given preorder used for dominance reasoning (see properties below). The assumed bound is only relevant for optimisation problems, and initially it is unbounded. We assume minimisation problems; analogous reasoning holds for maximisation problems.

\begin{definition}[Step, derivation]
A \emph{step} transforms a state $S$ into a state $S'$, written $S \to S'$. A \emph{derivation} is a sequence of steps $S_0 \to S_1 \to \dots \to S_n$ from the initial state $S_0$.
\end{definition}

The properties of a derivation depend on its steps and the state after the last step (final state $S_n$).

\begin{definition}[Properties of steps]
\label{def:abstract_properties}
A step $S \to S'$ satisfies one of the following properties:
\begin{itemize}
    \item \emph{Entailment}. Every assignment that satisfies the current constraints before the step also satisfies them after it: $\forall \assignment : \assignment \models C \implies \assignment \models C'$. Deleting a constraint is a special case; it may add solutions, which matters for outcome preservation (\cref{thm:abstract}).
    \item \emph{Objective strengthening}. The step assumes a better objective bound and keeps every assignment that satisfies this bound: $b' \leq b$ and $\forall \assignment : \assignment \models C \land \assignment(z) < b' \implies \assignment \models C'$.
    \item \emph{Redundance} and \emph{dominance}: every assignment the step removes has a witness assignment that is kept and is no worse with respect to the objective; for dominance, the witness only needs to satisfy the core constraints and must strictly precede the removed assignment in $\preceq$. These follow VeriPB~\cite{BGMN23Dominance} but generalise from 0-1 variables to integer variables.
\end{itemize}
\end{definition}

\begin{definition}[Refutation]
A derivation is a \emph{refutation} if its final constraints $C_n$ contain the empty nogood, i.e., a trivially infeasible constraint. 
\end{definition}

We now formalise the main claims that can be established given a derivation.

\begin{theorem}[Abstract soundness]
\label{thm:abstract}
Let $S_0 \to^* S_n$ be a derivation for a problem with constraints $C_0$ and objective variable $z$.
\begin{enumerate}
    \item \emph{Infeasibility}: if it is a refutation and $b_n = +\infty$, then no assignment satisfies the constraints $C_0$.
    \item \emph{Bounds and optimality}: if it is a refutation and $b_n < +\infty$, then every assignment $\assignment$ with $\assignment \models C_0$ satisfies $\assignment(z) \geq b_n$; if, in addition, $\assignment^* \models C_0$ and $\assignment^*(z) = b_n$, then $\assignment^*$ is an optimal assignment.
    \item \emph{Outcome preservation}: if no step adds solutions and $b_n = +\infty$, then $C_n$ is satisfiable if and only if $C_0$ is, and both have the same optimum.
\end{enumerate}

\end{theorem}

The definitions and claims of the abstract layer comprise ~280 lines of Rocq code, excluding the proofs of the claims. These guarantees can be inspected independently of the other layers.

\subsection{Concrete Layer}
\label{sec:concrete}

The concrete layer refines the abstract layer: every concrete step is proved to satisfy one of the abstract properties (\cref{def:abstract_properties}), so soundness (\cref{thm:abstract}) carries over to concrete proofs.

The concrete layer reasons natively over integer variables and their domains.
It defines specific steps to support a wide range of techniques of state-of-the-art solvers, including views~\cite{views}, presolving~\cite{papilo}, hypercube linear resolution in conflict analysis~\cite{CPAIOR26}, which has not been verified before, and redundance, dominance and symmetry breaking~\cite{BGMN23Dominance}.

Two design choices distinguish our proof system. First, every step is justified either by checking the form of the constraints involved, e.g., that a constraint results from substituting a view for a variable, or by inferences under \emph{conflict rules} (\cref{sec:rule_checkers}); both can be decided efficiently, which makes completeness attainable. Second, steps may be checked assuming \emph{root domains}, i.e., the facts about single variables established in the proof. This keeps proofs compact and faster to check.

\subsubsection{Inferences within Root Domains}

An \emph{inference} $\tuple{E, c, R}$ states that the nogood $E$ is a correct conflict explanation for the constraint $c$ according to the conflict rule $R$ (\cref{def:correct_explanation}). Inferences take the role of explanations in the reverse propagation step (\cref{section:preliminaries})
The nogoods are propagated by extended nogood propagation~\cite{extended_nogoods}, subsuming standard unit propagation~\cite{CDCL}.

A key difference from DRCP~\cite{flippo_et_al:LIPIcs.CP.2024.11} is that inferences are checked within the \emph{root domains}: the domains defined by the constraints of the current state over a single variable, i.e., the initial domains, nogoods over a single variable, and the objective bound. An inference therefore need not include these facts as atomic constraints. Other steps may also use the root domains, e.g., deleting a constraint satisfied by the root domains. Checking within the root domains is sound because the root domains are implied by the current constraints.

\textbf{Example.} Consider the constraint $c : 2x + y \leq 3$ with root domains $x \in [0, 2]$ and $y \in [0, 3]$. Without root domains, the linear rule requires the inference $\atomic{x \geq 2} \land \atomic{y \geq 0} \implies \bot$: if $x \geq 2$ and $y \geq 0$, then $2x + y$ is at least $4$, so the constraint $c$ is violated, whereas without $\atomic{y \geq 0}$, constraint $c$ can be satisfied, e.g., by $x = 2$ and $y = -1$. In our approach, $y \geq 0$ already holds within the root domains, so the inference $\atomic{x \geq 2} \implies \bot$ suffices.\hfill$\triangleleft$

Checking inferences within the root domains makes proofs smaller and usually faster to check, and allows solvers to log their explanations unchanged. In our experiments, the gain varies by instance: on a quarter of the instances, proofs are less than half the size, and on some, up to 97\% smaller and 93\% faster to check (\cref{sec:exp-domains}).

\subsubsection{Substitution with Views} 

Solvers use views~\cite{views}, representing a variable by an expression over another variable instead of a new variable: given $x = 2y + 1$, a solver may represent $x$ by $2y + 1$, and given $b \leftrightarrow x \leq 5$, it may represent $b$ by the atomic constraint $\atomic{x \leq 5}$. FlatZinc and existing proof formats for constraint programming~\cite{flippo_et_al:LIPIcs.CP.2024.11} are stated over variables, so reasoning over views must be expressed in terms of the original variables and their linking constraints. Our proof system supports views directly, through substitution.

A \emph{substitution step} uses a constraint of the current state that defines a variable $x$ as an expression $e$ and derives from a constraint $c$ the constraint $c[x := e]$, in which every occurrence of $x$ is replaced by $e$. The proof states the derived constraint in normal form, and the checker compares it with the normal form of $c[x := e]$; e.g., with the view $x := 2y + 1$, the constraint $x + y \leq 10$ becomes $2y + 1 + y \leq 10$, whose normal form is $3y \leq 9$, over which later inferences reason as the solver does.


A \emph{parametrisation} step transforms an equality over two variables into views of a fresh variable $t$, e.g., $2x + 3y = 7$ into $x = 3t + 2$ and $y = -2t + 1$; substitution then replaces $x$ and $y$ by these views.

\subsubsection{Other Steps}

The concrete layer contains further steps, listed in \cref{app:steps}: hypercube linear resolution~\cite{CPAIOR26}; decomposition, which replaces a constraint by simpler constraints, possibly over fresh variables, with the same solutions over the original variables; objective strengthening; redundance, dominance and symmetry breaking, adapted from VeriPB~\cite{BGMN23Dominance} to integer variables; and deletion, including justified deletion, which adds no solutions.

Every step is justified either by checking the form of the constraints involved or by inferences under conflict rules, allowing the checker to be complete (\cref{sec:decision}).

\subsection{Decision Layer}
\label{sec:decision}

The decision layer defines the checker: a decision procedure for every step and conflict rule of the concrete layer, each proved equivalent to its definition, combined into a procedure for every claim (\cref{section:preliminaries}). Formally, we prove:

\begin{theorem}
\label{thm:main}
Let $\csp$ be a constraint problem and $\varphi$ a claim about it. If the checker accepts a proof of $\varphi$ for $\csp$, then $\varphi$ holds for $\csp$ (soundness). If $\varphi$ is derivable for $\csp$ in the concrete proof system, then the checker accepts a proof of $\varphi$ for $\csp$ that consists of the steps of that derivation (completeness).
\end{theorem}

Given a FlatZinc model, the checker certifies the following claims:
\begin{itemize}
    \item \emph{Feasibility}, by evaluating a given solution against the constraints of the specification.
    \item \emph{Infeasibility and bounds}, by a proof that reaches the corresponding condition of \cref{thm:abstract}.
    \item \emph{Optimality}, by a solution together with a matching bound.
    \item \emph{Equisatisfiability or equioptimality} of a presolved problem, by a proof that adds no solutions,  assumes no bound, and ends with the presolved problem.
    \item \emph{Fixpoint} of a propagator on a given domain, by the retention checkers (\cref{sec:rule_checkers}).
\end{itemize}

\subsection{Trusted Base}
\label{sec:trusted_base}

A claim that the checker accepts holds provided the following are correct: the FlatZinc semantics, which transcribes the MiniZinc standard library (\cref{sec:spec}); the lexer for FlatZinc models; the grammar of FlatZinc models, adapted from the FlatZinc specification~\cite{flatzinc} and restricted to its integer and Boolean fragment, from which a verified parser is generated using Menhir~\cite{menhir}; the OCaml driver, which passes the model and the proof steps to the extracted functions and reports their verdict; and Rocq's kernel, its extraction to OCaml, which maps integers to arbitrary-precision integers, and the OCaml toolchain. The translation of FlatZinc models into our specification is proved to preserve the solutions and the objective of every model it accepts, and the checker is proved sound and complete (\cref{thm:main}). Completeness additionally relies on the reader of proof files.

The FlatZinc semantics transcribes the MiniZinc standard library, about 15 lines for each of its 78 constraints, which can be compared line by line with the library (\cref{app:fzn-cumulative,app:fzn-circuit}), plus about 1{,}500 lines for the structure of models and MiniZinc's helper functions (about 2{,}700 lines in total). Our specification, in contrast, is short: about 90 lines of core definitions (\cref{app:spec-core}) and 10 to 60 lines for each of its 32 types of constraint (about 1{,}100 lines in total). The abstract layer, about 280 lines, states the properties that make the steps sound, and completeness relies on the concrete layer: 34 conflict rules of 15 to 70 lines each, 10 steps in about 4{,}100 lines (of which 1{,}300 define substitution for each type of constraint), and about 1{,}800 lines for states and the general form of steps and conflict rules (about 7{,}400 lines in total). The rest need not be trusted, since Rocq verifies it against these layers: about 120{,}000 lines, mainly decision procedures and proofs.

\section{Experiments}
\label{sec:experiments}

We implemented our approach, named \croc{}, in Rocq and extracted it to OCaml. Our experiments show that a checker verified to be sound and complete is also practical. For the first time, state-of-the-art constraint programming solvers can be certified with almost all their techniques at a reasonable cost in time and disk space, as we demonstrate for Pumpkin~\cite{extended_nogoods,flippo_et_al:LIPIcs.CP.2024.11} and Huub~\cite{huub} on MiniZinc Challenge benchmarks. Every reduction of an integer programming presolver can also be verified on general integer programs, which was previously limited to 0-1 programs. Moreover, the retention checks of \croc{} detect propagators that miss inferences, which no previous checker can detect. The checker is modular: e.g., adding a constraint requires only its conflict rules and their decision procedures (\cref{sec:exp-case-study}). 

We support these claims with five questions:
\begin{enumerate}[label=\textbf{Q\arabic*}]
  \item \emph{Practicality.} Can state-of-the-art constraint programming solvers be certified at a reasonable cost? \croc{} verifies almost all proofs of both solvers in about the time of solving (median), and our initial proof logging only slows the solvers down by 15--30\%. Since \croc{} supports all of Pumpkin's techniques and its proofs are smaller, Pumpkin performs substantially better with \croc{} logging than with the previous approach (\cref{sec:exp-cp}).
  \item \emph{Design.} How much do root domains reduce the cost of proofs? Leaving out the premises implied by the root domains more than halves the proof size on a quarter of the instances, and on some reduces it by up to 97\% and the checking time by up to 93\% (\cref{sec:exp-domains}).
  \item \emph{Generality.} Does the approach apply beyond constraint programming, namely to integer programming? For the presolver PaPILO~\cite{papilo}, \croc{} is comparable to the verified VeriPB--CakePB pipeline on 0-1 programs with 10$\times$ smaller proofs (median), and it certifies presolving of general integer programs, which was previously out of reach (\cref{sec:exp-mip}).
  \item \emph{Guarantees.} Does retention checking detect errors that inference checking misses? It revealed defects in four of Pumpkin's propagators that inference checking cannot detect (\cref{sec:exp-retention}).
  \item \emph{Extensibility.} How much effort does supporting a new constraint take? Supporting \texttt{circuit} took about 100 lines of Rocq and a single conflict rule covering all three propagation rules of~\cite{circuitLCG}, added as a module without changing the checker (\cref{sec:exp-case-study}).
\end{enumerate}

On proofs that use only the steps of the DRCP checker~\cite{CP26drcp}, \croc{} is about twice as fast as the DRCP checker (median 1.9$\times$, at most 2.7$\times$; \cref{app:drcp}); we therefore check these proofs with \croc{} as well when comparing against the techniques previously supported (Q1). Huub and PaPILO read other input formats than FlatZinc; \cref{app:huub,app:papilo} describe how we convert them so that every proof refers to the original model.

All experiments ran on a machine with an AMD Ryzen Threadripper PRO 9955WX (16 cores) and 256 GB of memory, with at most one solver or checker per physical core. 

\subsection{Proof Logging for State-of-the-art CP Solvers}
\label{sec:exp-cp}

We show that our proof format and checker are practical for competitive solvers, and that supporting all of a
solver's constraints and techniques leads to notable gains in practice: previous work~\cite{CP26drcp} could certify only a subset. We instrumented two
state-of-the-art lazy clause generation solvers, Pumpkin and Huub. The proofs from Pumpkin cover all of its constraints and techniques, and the proofs from Huub all but a few. \croc{} also certifies hypercube linear resolution~\cite{CPAIOR26}, a recent technique in Pumpkin that combines resolution and cutting planes.

We ran both solvers with their standard configuration (free search) on the 2022--2026 MiniZinc Challenge instances, with a 20-minute competition time limit, and checked each proof with a limit of 1 hour and 32\,GB of memory. We measured the solving time with proof logging, the checking time and the proof size. We compare both times with the solving time without proof logging. A run that ends with a claim of optimality or infeasibility is certified by its proof; for a run that ends with a solution but no such claim, we certify the solution.

\begin{figure}[t]
  \centering
  \includegraphics[width=0.6\textwidth]{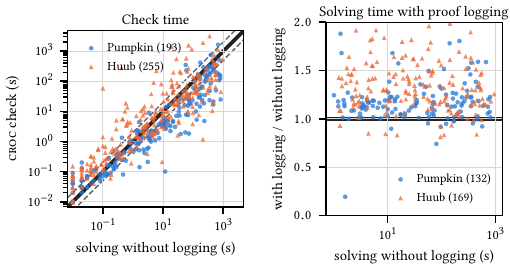}
  \caption{Pumpkin and Huub, one point per instance that the solver proves optimal or infeasible both with and without proof logging, against its solving time without proof logging. \textbf{Left:} time \croc{} takes to check the verified proofs; dashed lines mark a factor of 2. \textbf{Right:} solving time with proof logging divided by the solving time without, for runs of at least 1\,s (ratios below 1 are measurement noise). Solid lines mark equal values. Checking takes about half as long as solving for Pumpkin and about as long for Huub; proof logging slows solving by 15--30\%.}
  \label{fig:cp-solvers}
\end{figure}

\Cref{fig:cp-solvers} shows that checking is practical: it takes about half as long as solving for Pumpkin and about as long for Huub (medians). \croc{} verifies all but one of Pumpkin's 194 proofs and 255 of Huub's 266 (96\%). The remaining proofs exceed the time limit of the check or are not yet supported, and three are rejected because of a bug in Huub that \croc{} detected (\cref{app:huub}). Some Huub instances take substantially longer to check, e.g., when substitution steps are used on long linear sums many times. Proof logging slows the solvers down by 16\% for Pumpkin and 31\% for Huub at the median. Both the checking and the proof logging can be optimised further; nevertheless, competitive solvers can now be certified at a reasonable cost, which was previously not possible.

\begin{table}[t]
  \centering
  \footnotesize
  \caption{Pumpkin on the 2022--2026 MiniZinc Challenge instances (500 instances), 20 minutes per run.
    \textbf{Left:} without proof logging and with proof logging for \croc{} (all techniques) or for DRCP~\cite{CP26drcp} (the techniques DRCP
    supports): instances solved and MiniZinc Challenge complete score, with the three configurations scored against each other;
    the 57 instances on which Pumpkin's DRCP proof writer crashes are left out. Proof logging for \croc{} reduces the score
    only slightly, whereas restricting Pumpkin to the techniques that DRCP supports leads to notable performance degradation.
    \textbf{Right:} MiniZinc Challenge complete score of Pumpkin and Huub without proof logging (No log.), and with proof logging for \croc{}, either written to a file and checked afterwards (Check) or written to a pipe and checked while the solver runs (Pipe), with the three configurations of each solver scored against each other; with logging, the time of a run is the time until its result is verified (at most 20 minutes of solving and 1 hour of checking). Scores depend on the configurations scored together, so they are comparable only among those. Checking through a pipe scores higher than checking
    afterwards, but uses an additional processing core.}
  \label{tab:pumpkin-mzc}
  \begin{tabular}{lrrrrrr}
    \toprule
    & \multicolumn{2}{c}{No logging} & \multicolumn{2}{c}{\croc{}} & \multicolumn{2}{c}{DRCP~\cite{CP26drcp}} \\
    \cmidrule(lr){2-3} \cmidrule(lr){4-5} \cmidrule(lr){6-7}
    Year & Sol. & Score & Sol. & Score & Sol. & Score \\
    \midrule
    2022 & 38 & 101.6 & 36 & 94.0 & 28 & 44.3 \\
    2023 & 45 & 90.2 & 45 & 89.4 & 41 & 41.4 \\
    2024 & 46 & 100.5 & 45 & 92.4 & 37 & 50.1 \\
    2025 & 33 & 92.0 & 33 & 80.9 & 27 & 40.0 \\
    2026 & 33 & 90.3 & 33 & 92.4 & 31 & 50.3 \\
    \midrule
    Total & 195 & 474.8 & 192 & 449.1 & 164 & 226.2 \\
    \bottomrule
  \end{tabular}
  \hfill
  \begin{tabular}{lrrrrrr}
    \toprule
    & \multicolumn{3}{c}{Pumpkin} & \multicolumn{3}{c}{Huub} \\
    \cmidrule(lr){2-4} \cmidrule(lr){5-7}
    Year & No log. & Check & Pipe & No log. & Check & Pipe \\
    \midrule
    2022 & 91.9 & 73.0 & 93.1 & 97.8 & 62.2 & 76.0 \\
    2023 & 86.8 & 74.3 & 85.0 & 114.2 & 64.7 & 73.2 \\
    2024 & 94.0 & 68.7 & 86.3 & 118.9 & 71.6 & 94.5 \\
    2025 & 95.9 & 72.5 & 80.6 & 105.5 & 58.6 & 68.9 \\
    2026 & 88.1 & 79.7 & 96.2 & 103.5 & 59.2 & 63.3 \\
    \midrule
    Total & 456.6 & 368.1 & 441.3 & 539.9 & 316.2 & 375.9 \\
    \bottomrule
  \end{tabular}
\end{table}

We also compare Pumpkin with proof logging, using its full set of techniques, against using only the subset supported by the previous approach (DRCP~\cite{CP26drcp}). We leave out 57 instances on which Pumpkin's DRCP proof writer crashes because of an overflow. Table~\ref{tab:pumpkin-mzc} shows that the full set solves more instances and achieves a higher competition score: our approach allows the solver to retain its competitive advantage whilst also producing proofs.

We further investigate an alternative approach to certification, in which the proof is checked on the fly instead of being written to a file. The solver and the checker run in parallel: the solver writes its proof to a Linux pipe, which \croc{} reads as a stream. This requires an additional core for the checker, and no proof file is kept. We ran Pumpkin and Huub in this setting on all 500 instances. For most instances with at least 10\,s of solving time (91\% for Pumpkin and 75\% for Huub), the checker can follow the solver within 10\% of the solving time, so the performance with the pipe is at virtually no loss compared to without logging. \Cref{tab:pumpkin-mzc} (right) shows the overall scores.

\subsection{Native Reasoning With Domains}
\label{sec:exp-domains}

Our checker reasons over the domains of variables, so a proof need not restate facts that follow from them. For example, if $x \in [1, \infty)$, the inference $\top \implies y \leq 1$ from the constraint $x + y \leq 2$ is accepted by citing the constraint alone, without stating $x \geq 1$.

To measure the benefit, we instrumented Pumpkin to write its proofs in two forms: \emph{explicit} proofs state every premise, as DRCP requires, and \emph{implicit} proofs leave out the premises implied by the root domains, which our checker supports. We use \croc{} to check both. We ran Pumpkin with free search on the 2022--2026 MiniZinc Challenge instances (500 instances), with the competition's 20-minute limit for both forms. We compare the 185 instances on which both the explicit and the implicit proof are verified. We measure the proof size, checking time and logging time.

\begin{figure}[t]
  \centering
  \includegraphics[width=0.9\textwidth]{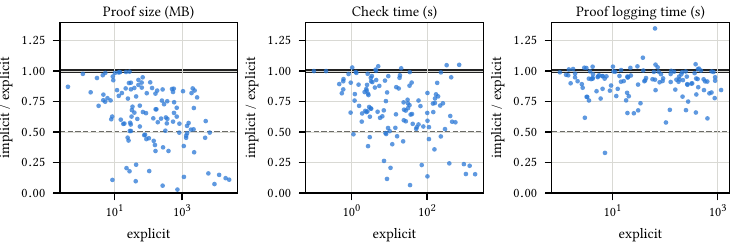}
  \caption{Implicit against explicit proofs from Pumpkin, one point per instance: of the 185 instances on which both are verified, the 124 whose explicit run takes at least 1\,s. \textbf{Left to right:} proof size, checking time and proof logging time, as the ratio implicit/explicit against the explicit value; the solid line marks equal values, the dashed line a factor of 2. On a quarter of these instances, implicit proofs are less than half the size, and on some, up to 97\% smaller and 93\% faster to check.}
  \label{fig:lenient-strict}
\end{figure}

Figure~\ref{fig:lenient-strict} shows that implicit proofs are smaller and faster to check, and that the gain grows with the size of the proof: on a quarter of the plotted instances, implicit proofs are less than half the size of explicit ones, and on some, up to 97\% smaller and 93\% faster to check. Logging them also takes slightly less time, since the solver writes less.

\subsection{Integer Programming Presolving}
\label{sec:exp-mip}

Although our focus is constraint programming, our checker applies to the presolving of integer programs. We certify the reductions of the presolver PaPILO~\cite{papilo}.

\subsubsection{0-1 Programs}

Certified presolving was previously available for 0-1 programs~\cite{cpaior24-presolving}, with proofs in the VeriPB format. We compare against its verified pipeline: the proofs are elaborated with VeriPB and checked with the formally verified checker CakePB.

We use the 2{,}361 instances of~\cite{cpaior24-presolving} and filter out instances that 1) have small certificates (the VeriPB proof is smaller than 100\,KB), or 2) on which PaPILO fails, either because of a bug in its VeriPB proof writer or because it exceeds the memory limit. This results in 241 instances. As in~\cite{cpaior24-presolving}, the presolver reports each reduction through its proof-logging hooks; we log every reported reduction and leave the presolver's behaviour unchanged.

\begin{figure}[t]
  \centering
  \begin{minipage}{0.3\textwidth}
    \centering
    \includegraphics[width=\textwidth]{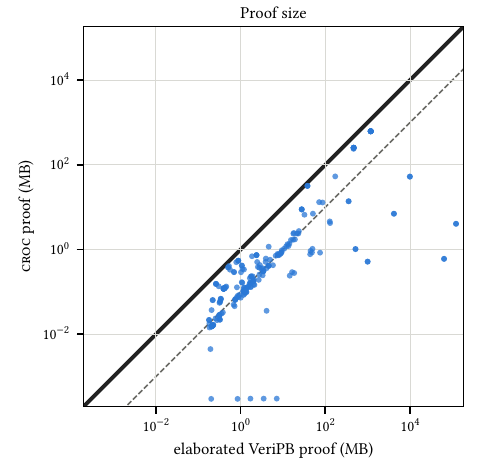}
  \end{minipage}\hspace{0.03\textwidth}
  \begin{minipage}{0.3\textwidth}
    \centering
    \includegraphics[width=\textwidth]{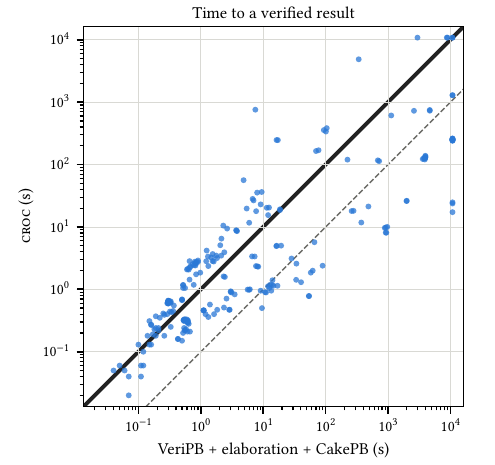}
  \end{minipage}
  \caption{Presolving of 0-1 programs with PaPILO on 241 instances, one point per instance: \croc{} against the verified CakePB pipeline (elaboration with VeriPB, checking with CakePB). \textbf{Left:} the size of the proof each verified checker reads (for CakePB, the elaborated proof). \textbf{Right:} the time to a verified result (presolving with proof logging and checking), with instances that a pipeline does not verify drawn at the 3-hour limit. Solid lines mark equal values, dashed lines a factor of 10. Our proofs are 10 times smaller at the median, and checking is faster in total (3.5 against 16 hours).}
  \label{fig:papilo-01}
\end{figure}

Figure~\ref{fig:papilo-01} compares the two pipelines per instance. \croc{} verifies every step and every deletion of 236 of the 241 instances, and the CakePB pipeline 223. Our proofs are smaller than the elaborated proofs that CakePB reads on every instance, by a factor of 10 at the median and 9.3\,GB against 421\,GB in total. This is because our checker natively supports the presolver's reductions and reasons over domains. On the 220 instances both verify, \croc{} takes 3.5 hours in total against 16 hours for the CakePB pipeline (shifted geometric mean 3.5\,s against 6.0\,s). The CakePB pipeline is faster on about half of the instances, mostly small ones (less than 2\,s) where reading the model dominates our checking time, and on a few with very long constraints, by up to two orders of magnitude; we have not yet optimised our checker for these. Overall, we conclude that our approach is also competitive with dedicated 0-1 approaches.

\subsubsection{General Integer Programs}

Certified presolving with general integer variables was considered substantially harder than the 0-1 case~\cite{cpaior24-presolving}. Our proof system supports it directly.

We considered the 141 instances of the MIPLIB~2017 collection with general integer variables and no continuous variables, filtering out instances that 1) PaPILO does not support (indicator constraints) or does not presolve, and 2) contain numbers that cannot be represented as exact integers, either in the instance or after PaPILO's floating-point presolving, leaving 101 instances.

For 91 of the 101 instances, the checker verifies every step and every deletion. The remaining 10 instances either exceed the time or memory limit or are not yet supported. These results demonstrate that our approach extends to general integer programs, which were previously out of reach.

\subsection{Retention Checking}
\label{sec:exp-retention}

We evaluate whether retention checking detects errors in propagators in practice. We extended Pumpkin to write \emph{fixpoint claims} into its proofs: whenever a propagator reaches a fixpoint, it states the domains of the variables of its constraint and the conflict rule that the propagator implements. \croc{} verifies each claim, i.e., that assigning any retention value of these domains leaves the rule without a conflict (\cref{def:retention}). We ran Pumpkin for 60\,s with free search on the 2022--2026 MiniZinc Challenge instances (the 490 of 500 that flatten for Pumpkin); this shows whether errors can be detected quickly. 

Retention checking revealed defects in four of Pumpkin's propagators. None of them can be detected by inference checking: each propagator performs only sound inferences but fails to prune values that its specification requires it to remove.
\begin{itemize}
  \item \emph{Multiplication} (10 of 98 instances): the propagator is documented to enforce bounds(R) consistency, but does not when the domain of a factor contains negative and positive values.
  \item \emph{Minimum} (3 of 70 instances) and \emph{reified disequality} (5 of 303): after preprocessing, a constraint may contain the same variable twice, e.g., $y = \min(x, x)$ or $b \leftrightarrow x \neq x$. The propagator treats the two occurrences as distinct variables and misses a propagation.
  \item \emph{Reified binary equality} (58 of 303 instances): the propagator implements an incremental algorithm that, in some cases, does not update its data structures correctly when backtracking, and so misses a propagation.
\end{itemize}
These findings highlight the value of retention checking. Because such defects do not lead to unsound behaviour, they cannot be detected through inference checking; nevertheless, a propagator that is weaker than its specification can reduce the solver's performance and distort empirical evaluations, for instance when propagation algorithms are compared with one another.

\subsection{Case Study}
\label{sec:exp-case-study}

We demonstrate the flexibility of our framework by adding the \texttt{circuit} constraint, which the drone model of \cref{fig:drone} uses, together with its conflict rules. We cover the propagation of \texttt{circuit} in lazy clause generation solvers~\cite{circuitLCG}, whose certification was previously the subject of a dedicated paper using pseudo-Boolean proof logging (VeriPB~\cite{mcilree2024circuit}). In our framework, the constraint and its conflict rules are short, readable conditions.

We engineered \croc{} so that a new conflict rule requires no change to the checker: the rule, its checker and their proofs are written in separate files, registered, and the checker is recompiled. Adding a new constraint extends the specification with its definition, which is the only part a user must trust. We walk through both for \texttt{circuit}.

First, in line with our separation of concepts and constraints, the specification defines standard graph concepts: multigraphs, walks and Hamiltonian cycles. It also defines the \emph{successor graph} of an assignment $\alpha$ to $\mathit{next}_1, \dots, \mathit{next}_n$: it has the nodes $1, \dots, n$, and node $i$ has an edge to node $\alpha(\mathit{next}_i)$. \Cref{app:circuit} gives these definitions in Rocq.

We then define \texttt{circuit} with these concepts: $\mathit{circuit}(\mathit{next}_1, \dots, \mathit{next}_n)$ holds under an assignment $\alpha$ when its successor graph has a Hamiltonian cycle. In Rocq, the definition reads:

\lstdefinelanguage{Rocq}{
  morekeywords={Definition,Record,Inductive,forall,exists,let,in,match,with,end,Prop,fun},
  sensitive=true,
  morecomment=[s]{(*}{*)},
}
\begin{lstlisting}[language=Rocq,basicstyle=\ttfamily\footnotesize,keywordstyle=\color{mznkeyword}\bfseries,commentstyle=\color{mzncomment}\itshape,aboveskip=4pt,belowskip=4pt]
Record CircuitDescription := { circuit_successors : list BasicIntegerExpression }.

Definition circuit_constraint (c : CircuitDescription) (assignment : Assignment) : Prop :=
  let successors :=
    map (fun expression => Z.to_nat (evaluate expression assignment)) c.(circuit_successors) in
  exists graph,
    is_successor_graph graph successors
    /\ has_hamiltonian_cycle graph.
\end{lstlisting}

\noindent Together with the supporting definitions, this is about 100 lines of Rocq.

We note that MiniZinc's standard library defines \texttt{circuit} differently, by a decomposition with auxiliary variables that number the nodes along the cycle (\cref{app:fzn-circuit}). Our FlatZinc semantics transcribes this decomposition, and the lowering is proved to preserve its meaning for every \texttt{circuit} with at least two nodes. A constraint can thus be specified using the concepts that best fit it, while its correctness with respect to MiniZinc is proven.

Next, we add a conflict rule for \texttt{circuit}: connectivity, which detects a conflict when the covering graph $G(D)$, with an edge $i \to j$ whenever $j \in D(\mathit{next}_i)$ (\cref{sec:conflict_rules}), is not strongly connected:

\begin{lstlisting}[language=Rocq,basicstyle=\ttfamily\footnotesize,keywordstyle=\color{mznkeyword}\bfseries,commentstyle=\color{mzncomment}\itshape,aboveskip=4pt,belowskip=4pt]
Definition CircuitConnectivityConflict (c : CircuitDescription) (domain_store : DomainStore) :=
  exists graph,
    covers_domains graph c.(circuit_successors) domain_store
    /\ ~ is_strongly_connected graph.
\end{lstlisting}

\noindent \Cref{app:circuit} gives \texttt{covers\_domains}. This single rule covers all three propagation rules of Francis and Stuckey~\cite{circuitLCG}, namely prevent, check, and the rule based on strongly connected components: in each case, $G(D)$ is not strongly connected. The rule is proved sound, and its checker sound and complete; none of this changed the rest of \croc{}.

In summary, supporting \texttt{circuit} took a short definition over standard graph concepts and a conflict rule whose condition fits in a few lines, both easy to read and to compare with the literature. Earlier, certifying the propagation of individual constraints was the subject of dedicated research papers, e.g., for \texttt{all\_different}~\cite{elffers2020alldifferent}, \texttt{circuit}~\cite{mcilree2024circuit} and multiplication~\cite{mcilree2025certifying}. In our framework, the remaining work is proving the rule sound and its checker sound and complete in Rocq. Since these proofs are not trusted but checked by Rocq, they are well suited to AI assistance. In return, we obtain completeness, which was previously not possible, and retention checking for free: the same definition lets \croc{} verify the solver's claims that it reached a fixpoint for \texttt{circuit} (\cref{sec:exp-retention}).

\section{Related Work}
\label{sec:related_work}

\textbf{Verified proof checkers.} In proof logging, a solver emits a proof of its claim, which an independent checker validates; since checking is much simpler than solving, the checker can be formally verified. Proof logging is standard in SAT solving, where proofs in the DRAT and LRAT formats~\cite{Wetzler2014-Other,Cruz-Filipe2017-Other} are checked by formally verified checkers such as cake\_lpr~\cite{cakelpr} and GRAT~\cite{grat}. It has been extended to pseudo-Boolean reasoning with VeriPB~\cite{BGMN23Dominance} and its verified checker CakePB~\cite{cakePB}, to integer programming with VIPR~\cite{Cheung2017-Other-01} and its verified checker in CakeML~\cite{viprCakeML}, and to SMT~\cite{deMoura2008-Other,Barbosa2022-Other-01}.

These checkers are proved sound, but not complete. GRAT~\cite{grat} and Lammich's LRAT checker~\cite{lam} test completeness empirically on benchmarks, and the correctness theorem of GRAT is also satisfied by a checker that always fails. CakePB rejects proofs that do not conform to its algorithm. A further problem is that the proof formats are defined informally, so the accepted proofs are in effect defined by the code of the checker, which may deviate from the intended definition: DRAT checkers ignore the deletion of unit clauses, and thus accept a different class of proofs than the original definition of DRAT~\cite{rebolaPardoBiere2018twoflavors}, with the result that many solver proofs are incorrect under that definition~\cite{altmanninger2020frying}. This motivated us to explore formally defining the proof system separately from the checker, so that completeness can be stated and proved.

\textbf{Certifying constraint programming.} Transferring certification success from SAT and pseudo-Boolean solving to constraint programming has proven difficult because of the variety of constraints and techniques. Veksler and Strichman~\cite{vekslerStrichman2010} produce proofs of unsatisfiability by resolution over signed clauses, with parameterised, constraint-specific inference rules that derive the first clauses from the constraints; these rules are proved sound on paper for a few constraints, and no checker for the proofs is reported. Their inference rules resemble our conflict rules, which we additionally verify and decide completely; our proofs also certify bounds and optimality.

Gange et al.~\cite{Gange} formalise a checker for a specific solver and a subset of its techniques and constraints based on the internal representation of the solver. The Glasgow Constraint Solver logs pseudo-Boolean proofs for all of its constraints~\cite{Gocht2022-Other,mcilreeGlobal}, which CakePB can check, but these proofs refer to a pseudo-Boolean encoding of the model rather than to the model in a standard format such as FlatZinc. These two approaches incur threefold to orders-of-magnitude slowdowns and may require prohibitive disk space for the proofs, whereas our approach does not have these limitations.

DRCP~\cite{flippo_et_al:LIPIcs.CP.2024.11} reduces the logging overhead by logging a proof sketch during solving and elaborating it afterwards into a full proof stated over the FlatZinc model; its checker has been formally verified~\cite{CP26drcp} and reasons over integer variables, but supports only a small set of constraints and, by design, is not complete. In contrast, our checker reasons natively over integer expressions, is complete, certifies retention, and covers almost all techniques of two state-of-the-art solvers.

All of these approaches certify the inferences that a solver makes, but not the inferences it misses: a proof cannot show that a propagator removed every value it should have, e.g., that it achieves bounds consistency. Such errors leave the results correct but make the solver weaker than intended, and they can distort empirical comparisons. \croc{} certifies retention at every fixpoint that a proof claims, which, to our knowledge, no previous approach certifies.

Apart from inferences that are implied by the model, solvers use reasoning based on symmetry breaking and dominance, which removes solutions but preserves feasibility or the optimal value. In SAT, DRAT proofs certify such reasoning with resolution asymmetric tautologies~\cite{Wetzler2014-Other}, and verified checkers support them and the more general propagation redundancy~\cite{Cruz-Filipe2017-Other,cakelpr}; VeriPB extends this to optimisation with redundance- and dominance-based rules~\cite{BGMN23Dominance}. Our checker \croc{} supports steps that are not implied by the model, for dominance and redundance (\cref{sec:concrete}).

\textbf{Certified presolving.} Presolving transforms a problem into a simpler one with the same outcome. For 0-1 integer programs, the reductions of the presolver PaPILO are certified by VeriPB proofs~\cite{cpaior24-presolving}, and MaxSAT preprocessing is certified similarly
~\cite{certifiedMaxSATPreprocessing}.
Extending this to general integer programs has been described as considerably harder~\cite{cpaior24-presolving}, which is now possible in our work using concrete layer steps (\cref{sec:concrete}).

\textbf{Semantics of constraint languages.} MiniZinc documents its constraints in prose and defines each FlatZinc constraint in its standard library by a decomposition into simpler constraints~\cite{minizinc,flatzinc}, but gives them no formal semantics. Frisch and Stuckey~\cite{frischStuckey2009} define a relational semantics for partial functions in constraint languages, which we follow for operations such as integer division. Danzinger and Musliu~\cite{danzinger2026} formalise a fragment of MiniZinc in Lean~4, including the all-different, cumulative and circuit constraints, with a translation from models into their formalisation that is validated by testing. The verified DRCP checker~\cite{CP26drcp} defines its own representation of the FlatZinc constraints it supports, a small subset of FlatZinc, and trusts that the translation of a model into this representation preserves its meaning. In comparison, we define a formal semantics of a large part of FlatZinc by transcribing the definitions of the MiniZinc standard library, and prove that our specification, whose constraints range over integer expressions as solvers reason about them, agrees with it on every model the checker accepts.

\textbf{Verified solvers.} A verified solver is itself formally proved correct, so that its results need no separate certificate. Examples are a constraint solver in Coq~\cite{carlierCertifiedConstraintSolver2012}, the SAT solver IsaSAT~\cite{fleury2018verified} and CreuSAT~\cite{skotaam2022creusat}. Verifying state-of-the-art implementations remains challenging, however, so the performance of verified solvers is not yet competitive.

\textbf{Testing.} Fuzzing~\cite{brummayer2009fuzzing,niemetz2022murxla,paxian2026maxsat,vanroose2024mutational} and metamorphic testing~\cite{akgun2018metamorphic} compare the outputs of solvers on generated or modified instances, and SolverCheck~\cite{gillard2019solvercheck} compares propagators with a trusted reference implementation on generated domains. These approaches find errors without giving guarantees. SolverCheck, like our retention checking, detects propagators that remove too few values, but its reference propagators are deliberately simple and inefficient, which limits it to small generated instances; \croc{} checks retention with efficient verified decision procedures.


\section{Conclusion}
\label{sec:conclusion}

We presented \croc{}, the first proof checker for combinatorial solvers that is verified to be both sound and complete, built on conflict rules, which specify propagators independently of their algorithms. Because a conflict rule states exactly what a propagator guarantees, it can also serve as the specification for verifying propagators themselves, not only their outputs. More broadly, extending the proof system to floating-point numbers, as used by integer programming solvers and presolvers, is a natural next step.

\textbf{AI Use.} We used AI assistants to help with the Rocq development, the proof logging in the solvers and the experimental scripts, to cross-check the paper against the code, the experiments and the literature, and to polish text. The guarantees of \croc{} do not depend on this use: Rocq's kernel checks every proof, the trusted definitions (\cref{sec:trusted_base}) were written by the authors, and every reported result of \croc{} was obtained with the verified, extracted checker.

\section*{Data-Availability Statement}

\anon[The Rocq development of \croc{}, comprising the FlatZinc semantics, the specification, the proof system, the decision procedures and all proofs, is provided as anonymized supplementary material, with instructions to build the checker and a guide that maps the sections of this paper to the code. Following the PLDI process, in which Artifact Evaluation takes place after notification, we will submit an artifact with the checker, the proof-logging extensions of Pumpkin, Huub and PaPILO as patches against their public versions, the benchmark instances and the scripts to reproduce all experiments.]{The Rocq development of \croc{}, comprising the FlatZinc semantics, the specification, the proof system, the decision procedures and all proofs, as well as the proof-logging extensions of Pumpkin, Huub and PaPILO and the scripts to reproduce all experiments, will be made publicly available with the final version of this paper.}

\bibliography{acmart}

\begin{thebibliography}{10}

\bibitem{akgun2018metamorphic}
{\"O}zg{\"u}r Akg{\"u}n, Ian~P. Gent, Christopher Jefferson, Ian Miguel, and Peter Nightingale.
\newblock Metamorphic testing of constraint solvers.
\newblock In {\em Principles and Practice of Constraint Programming ({CP} 2018)}, Lecture Notes in Computer Science, pages 727--736. Springer, 2018.
\newblock \href {https://doi.org/10.1007/978-3-319-98334-9_46} {\path{doi:10.1007/978-3-319-98334-9_46}}.

\bibitem{altmanninger2020frying}
Johannes Altmanninger and Adri{\'a}n Rebola-Pardo.
\newblock Frying the egg, roasting the chicken: Unit deletions in {DRAT} proofs.
\newblock In {\em Proceedings of the 9th {ACM} {SIGPLAN} International Conference on Certified Programs and Proofs ({CPP})}, pages 61--70. ACM, 2020.
\newblock \href {https://doi.org/10.1145/3372885.3373821} {\path{doi:10.1145/3372885.3373821}}.

\bibitem{antuoriSolvingAgileEarth2025}
Valentin Antuori, Damien~T. Wojtowicz, and Emmanuel Hebrard.
\newblock Solving the {{Agile Earth Observation Satellite Scheduling Problem}} with {{CP}} and {{Local Search}}.
\newblock In Maria~Garcia {de la Banda}, editor, {\em 31st {{International Conference}} on {{Principles}} and {{Practice}} of {{Constraint Programming}} ({{CP}} 2025)}, volume 340 of {\em Leibniz {{International Proceedings}} in {{Informatics}} ({{LIPIcs}})}, pages 3:1--3:22, Dagstuhl, Germany, 2025. Schloss Dagstuhl -- Leibniz-Zentrum f\"ur Informatik.
\newblock \href {https://doi.org/10.4230/LIPIcs.CP.2025.3} {\path{doi:10.4230/LIPIcs.CP.2025.3}}.

\bibitem{Barbosa2022-Other-01}
Haniel Barbosa, Clark Barrett, Martin Brain, Gereon Kremer, Hanna Lachnitt, Makai Mann, Abdalrhman Mohamed, Mudathir Mohamed, Aina Niemetz, Andres N{\"{o}}tzli, Alex Ozdemir, Mathias Preiner, Andrew Reynolds, Ying Sheng, Cesare Tinelli, and Yoni Zohar.
\newblock {cvc5}: A versatile and industrial-strength {SMT} solver.
\newblock In {\em Tools and Algorithms for the Construction and Analysis of Systems ({TACAS})}, Lecture Notes in Computer Science, pages 415--442. Springer, 2022.
\newblock \href {https://doi.org/10.1007/978-3-030-99524-9_24} {\path{doi:10.1007/978-3-030-99524-9_24}}.

\bibitem{beldiceanuSustainableDevelopmentConstraint2014}
Nicolas Beldiceanu, Pierre Flener, Jean-No{\"e}l Monette, Justin Pearson, and Helmut Simonis.
\newblock Toward sustainable development in constraint programming.
\newblock {\em Constraints}, 19(2):139--149, April 2014.
\newblock \href {https://doi.org/10.1007/s10601-013-9152-4} {\path{doi:10.1007/s10601-013-9152-4}}.

\bibitem{bleukxModelingExplainingIndustrial2025}
Ignace Bleukx, Ryma Boumazouza, Tias Guns, Nadine Laage, and Guillaume Poveda.
\newblock Modeling and {{Explaining}} an {{Industrial Workforce Allocation}} and {{Scheduling Problem}}.
\newblock In Maria~Garcia {de la Banda}, editor, {\em 31st {{International Conference}} on {{Principles}} and {{Practice}} of {{Constraint Programming}} ({{CP}} 2025)}, volume 340 of {\em Leibniz {{International Proceedings}} in {{Informatics}} ({{LIPIcs}})}, pages 6:1--6:24, Dagstuhl, Germany, 2025. Schloss Dagstuhl -- Leibniz-Zentrum f\"ur Informatik.
\newblock \href {https://doi.org/10.4230/LIPIcs.CP.2025.6} {\path{doi:10.4230/LIPIcs.CP.2025.6}}.

\bibitem{BGMN23Dominance}
Bart Bogaerts, Stephan Gocht, Ciaran McCreesh, and Jakob Nordström.
\newblock Certified dominance and symmetry breaking for combinatorial optimisation.
\newblock {\em Journal of Artificial Intelligence Research}, 77:1539\nobreakdash--1589, August 2023.
\newblock Preliminary version in \emph{AAAI~'22}.

\bibitem{brummayer2009fuzzing}
Robert Brummayer and Armin Biere.
\newblock Fuzzing and delta-debugging {SMT} solvers.
\newblock In {\em Proceedings of the 7th International Workshop on Satisfiability Modulo Theories (SMT)}, 2009.

\bibitem{carlierCertifiedConstraintSolver2012}
Matthieu Carlier, Catherine Dubois, and Arnaud Gotlieb.
\newblock A {{Certified Constraint Solver}} over {{Finite Domains}}.
\newblock In {\em {{FM}} 2012: {{Formal Methods}}}, Lecture {{Notes}} in {{Computer Science}}, pages 116--131, 2012.

\bibitem{caseau1997}
Yves Caseau and Fran{\c{c}}ois Laburthe.
\newblock Solving small {TSPs} with constraints.
\newblock In {\em Proceedings of the 14th International Conference on Logic Programming ({ICLP})}, pages 316--330. MIT Press, 1997.

\bibitem{Cheung2017-Other-01}
Kevin K.~H. Cheung, Ambros Gleixner, and Daniel~E. Steffy.
\newblock Verifying integer programming results.
\newblock In {\em Integer Programming and Combinatorial Optimization ({IPCO} 2017)}, Lecture Notes in Computer Science, pages 148--160. Springer, 2017.
\newblock \href {https://doi.org/10.1007/978-3-319-59250-3_13} {\path{doi:10.1007/978-3-319-59250-3_13}}.

\bibitem{choiFiniteDomainBounds2006}
C.~W. Choi, W.~Harvey, J.~H.~M. Lee, and P.~J. Stuckey.
\newblock Finite {{Domain Bounds Consistency Revisited}}.
\newblock In Abdul Sattar and Byeong-ho Kang, editors, {\em {{AI}} 2006: {{Advances}} in {{Artificial Intelligence}}}, pages 49--58, Berlin, Heidelberg, 2006. Springer.
\newblock \href {https://doi.org/10.1007/11941439_9} {\path{doi:10.1007/11941439_9}}.

\bibitem{Cruz-Filipe2017-Other}
Lu\'{\i}s Cruz-Filipe, Marijn J.~H. Heule, Warren~A. Hunt, Jr., Matt Kaufmann, and Peter Schneider-Kamp.
\newblock Efficient certified {RAT} verification.
\newblock In {\em Automated Deduction -- {CADE} 26}, Lecture Notes in Computer Science, pages 220--236. Springer, 2017.
\newblock \href {https://doi.org/10.1007/978-3-319-63046-5_14} {\path{doi:10.1007/978-3-319-63046-5_14}}.

\bibitem{danzinger2026}
Philipp Danzinger and Nysret Musliu.
\newblock From {LLM} suggestions to {Lean} proofs: Verified redundant constraints for {MiniZinc}.
\newblock In Nicolas Beldiceanu, editor, {\em 32nd International Conference on Principles and Practice of Constraint Programming ({CP} 2026)}, volume 379 of {\em Leibniz International Proceedings in Informatics (LIPIcs)}, pages 17:1--17:19. Schloss Dagstuhl -- Leibniz-Zentrum f{\"u}r Informatik, 2026.
\newblock \href {https://doi.org/10.4230/LIPIcs.CP.2026.17} {\path{doi:10.4230/LIPIcs.CP.2026.17}}.

\bibitem{deMoura2008-Other}
Leonardo de~Moura and Nikolaj Bj\o{}rner.
\newblock {Z3}: An efficient {SMT} solver.
\newblock In {\em Tools and Algorithms for the Construction and Analysis of Systems ({TACAS})}, Lecture Notes in Computer Science, pages 337--340. Springer, 2008.
\newblock \href {https://doi.org/10.1007/978-3-540-78800-3_24} {\path{doi:10.1007/978-3-540-78800-3_24}}.

\bibitem{huub}
Jip~J. Dekker, Alexey Ignatiev, Peter~J. Stuckey, and Allen~Z. Zhong.
\newblock {Towards Modern and Modular SAT for LCG}.
\newblock In {\em 31st International Conference on Principles and Practice of Constraint Programming (CP 2025)}, volume 340 of {\em Leibniz International Proceedings in Informatics (LIPIcs)}, pages 42:1--42:12. Schloss Dagstuhl -- Leibniz-Zentrum f{\"u}r Informatik, 2025.
\newblock \href {https://doi.org/10.4230/LIPIcs.CP.2025.42} {\path{doi:10.4230/LIPIcs.CP.2025.42}}.

\bibitem{distlerSemigroups10}
Andreas Distler, Chris Jefferson, Tom Kelsey, and Lars Kotthoff.
\newblock The semigroups of order 10.
\newblock In {\em Principles and Practice of Constraint Programming ({CP} 2012)}, volume 7514 of {\em Lecture Notes in Computer Science}, pages 883--899. Springer, 2012.
\newblock \href {https://doi.org/10.1007/978-3-642-33558-7_63} {\path{doi:10.1007/978-3-642-33558-7_63}}.

\bibitem{elffers2020alldifferent}
Jan Elffers, Stephan Gocht, Ciaran McCreesh, and Jakob Nordstr{\"o}m.
\newblock Justifying all differences using {pseudo-Boolean} reasoning.
\newblock In {\em Proceedings of the AAAI Conference on Artificial Intelligence}, volume~34, pages 1486--1494, 2020.
\newblock \href {https://doi.org/10.1609/aaai.v34i02.5507} {\path{doi:10.1609/aaai.v34i02.5507}}.

\bibitem{fleury2018verified}
Mathias Fleury, Jasmin~Christian Blanchette, and Peter Lammich.
\newblock A verified {SAT} solver with watched literals using {Imperative HOL}.
\newblock In {\em Proceedings of the 7th {ACM} {SIGPLAN} International Conference on Certified Programs and Proofs ({CPP})}, pages 158--171. ACM, 2018.
\newblock \href {https://doi.org/10.1145/3167080} {\path{doi:10.1145/3167080}}.

\bibitem{flippo_et_al:LIPIcs.CP.2024.11}
Maarten Flippo, Konstantin Sidorov, Imko Marijnissen, Jeff Smits, and Emir Demirovi\'{c}.
\newblock {A Multi-Stage Proof Logging Framework to Certify the Correctness of CP Solvers}.
\newblock In Paul Shaw, editor, {\em 30th International Conference on Principles and Practice of Constraint Programming (CP 2024)}, volume 307 of {\em Leibniz International Proceedings in Informatics (LIPIcs)}, pages 11:1--11:20, Dagstuhl, Germany, 2024. Schloss Dagstuhl -- Leibniz-Zentrum f{\"u}r Informatik.
\newblock \href {https://doi.org/10.4230/LIPIcs.CP.2024.11} {\path{doi:10.4230/LIPIcs.CP.2024.11}}.

\bibitem{CP26drcp}
Maarten Flippo, Konstantin Sidorov, Tip ten Brink, Cl\'{e}ment Pit-Claudel, and Emir Demirovi\'{c}.
\newblock {Formally Verified Certification of Constraint Programming Proofs}.
\newblock In {\em 32nd International Conference on Principles and Practice of Constraint Programming (CP 2026)}, volume 379 of {\em Leibniz International Proceedings in Informatics (LIPIcs)}, pages 24:1--24:23. Schloss Dagstuhl -- Leibniz-Zentrum f{\"u}r Informatik, 2026.
\newblock \href {https://doi.org/10.4230/LIPIcs.CP.2026.24} {\path{doi:10.4230/LIPIcs.CP.2026.24}}.

\bibitem{CPAIOR26}
Maarten Flippo, Peter~J. Stuckey, and Emir Demirovi\'{c}.
\newblock Resolution meets cutting planes: Introducing hypercube linear resolution.
\newblock In {\em Integration of Constraint Programming, Artificial Intelligence, and Operations Research ({CPAIOR} 2026)}, pages 155--172. Springer, 2026.
\newblock \href {https://doi.org/10.1007/978-3-032-27242-3_10} {\path{doi:10.1007/978-3-032-27242-3_10}}.

\bibitem{circuitLCG}
Kathryn~Glenn Francis and Peter~J. Stuckey.
\newblock Explaining circuit propagation.
\newblock {\em Constraints}, 19(1):1--29, Jan 2014.
\newblock \href {https://doi.org/10.1007/s10601-013-9148-0} {\path{doi:10.1007/s10601-013-9148-0}}.

\bibitem{frischStuckey2009}
Alan~M. Frisch and Peter~J. Stuckey.
\newblock The proper treatment of undefinedness in constraint languages.
\newblock In {\em Principles and Practice of Constraint Programming -- {CP} 2009}, volume 5732 of {\em Lecture Notes in Computer Science}, pages 367--382. Springer, 2009.
\newblock \href {https://doi.org/10.1007/978-3-642-04244-7_30} {\path{doi:10.1007/978-3-642-04244-7_30}}.

\bibitem{Gange}
Graeme Gange, Geoffrey Chu, and Peter~J. Stuckey.
\newblock Certifying optimality in constraint programming.
\newblock Manuscript, \url{https://people.eng.unimelb.edu.au/pstuckey/papers/certified-cp.pdf}, 2023.

\bibitem{rup}
Allen~Van Gelder.
\newblock Verifying {RUP} proofs of propositional unsatisfiability.
\newblock In {\em International Symposium on Artificial Intelligence and Mathematics ({ISAIM})}, 2008.

\bibitem{geraultAES2020}
David Gerault, Pascal Lafourcade, Marine Minier, and Christine Solnon.
\newblock Computing {AES} related-key differential characteristics with constraint programming.
\newblock {\em Artificial Intelligence}, 278:103183, 2020.
\newblock \href {https://doi.org/10.1016/j.artint.2019.103183} {\path{doi:10.1016/j.artint.2019.103183}}.

\bibitem{gillard2019solvercheck}
Xavier Gillard, Pierre Schaus, and Yves Deville.
\newblock {SolverCheck}: Declarative testing of constraints.
\newblock In {\em Principles and Practice of Constraint Programming ({CP} 2019)}, Lecture Notes in Computer Science, pages 565--582. Springer, 2019.
\newblock \href {https://doi.org/10.1007/978-3-030-30048-7_33} {\path{doi:10.1007/978-3-030-30048-7_33}}.

\bibitem{papilo}
Ambros Gleixner, Leona Gottwald, and Alexander Hoen.
\newblock {PaPILO}: A parallel presolving library for integer and linear optimization with multiprecision support.
\newblock {\em INFORMS Journal on Computing}, 35(6):1329--1341, 2023.
\newblock \href {https://doi.org/10.1287/ijoc.2022.0171} {\path{doi:10.1287/ijoc.2022.0171}}.

\bibitem{cakePB}
Stephan Gocht, Ciaran McCreesh, Magnus~O. Myreen, Jakob Nordstr{\"o}m, Andy Oertel, and Yong~Kiam Tan.
\newblock End-to-end verification for subgraph solving.
\newblock In {\em Proceedings of the {AAAI} Conference on Artificial Intelligence}, volume~38, pages 8038--8047, 2024.
\newblock \href {https://doi.org/10.1609/aaai.v38i8.28642} {\path{doi:10.1609/aaai.v38i8.28642}}.

\bibitem{Gocht2022-Other}
Stephan Gocht, Ciaran McCreesh, and Jakob Nordstr{\"{o}}m.
\newblock An auditable constraint programming solver.
\newblock In {\em 28th International Conference on Principles and Practice of Constraint Programming ({CP} 2022)}, volume 235 of {\em Leibniz International Proceedings in Informatics (LIPIcs)}, pages 25:1--25:18. Schloss Dagstuhl -- Leibniz-Zentrum f{\"u}r Informatik, 2022.
\newblock \href {https://doi.org/10.4230/LIPIcs.CP.2022.25} {\path{doi:10.4230/LIPIcs.CP.2022.25}}.

\bibitem{cpaior24-presolving}
Alexander Hoen, Andy Oertel, Ambros Gleixner, and Jakob Nordstr{\"o}m.
\newblock Certifying {MIP}-based presolve reductions for 0--1 integer linear programs.
\newblock In {\em Integration of Constraint Programming, Artificial Intelligence, and Operations Research ({CPAIOR})}, volume 14742 of {\em Lecture Notes in Computer Science}, pages 310--328. Springer, 2024.
\newblock \href {https://doi.org/10.1007/978-3-031-60597-0_20} {\path{doi:10.1007/978-3-031-60597-0_20}}.

\bibitem{certifiedMaxSATPreprocessing}
Hannes Ihalainen, Andy Oertel, Yong~Kiam Tan, Jeremias Berg, Matti J{\"a}rvisalo, Magnus~O. Myreen, and Jakob Nordstr{\"o}m.
\newblock Certified {MaxSAT} preprocessing.
\newblock In {\em Automated Reasoning ({IJCAR})}, volume 14739 of {\em Lecture Notes in Artificial Intelligence}, pages 396--418. Springer, 2024.
\newblock \href {https://doi.org/10.1007/978-3-031-63498-7_24} {\path{doi:10.1007/978-3-031-63498-7_24}}.

\bibitem{menhir}
Jacques-Henri Jourdan, Fran{\c{c}}ois Pottier, and Xavier Leroy.
\newblock Validating {LR(1)} parsers.
\newblock In {\em European Symposium on Programming ({ESOP})}, volume 7211 of {\em Lecture Notes in Computer Science}, pages 397--416. Springer, 2012.
\newblock \href {https://doi.org/10.1007/978-3-642-28869-2_20} {\path{doi:10.1007/978-3-642-28869-2_20}}.

\bibitem{CPoptimizer}
Philippe Laborie, J{\'e}r{\^o}me Rogerie, Paul Shaw, and Petr Vil{\'\i}m.
\newblock {IBM ILOG CP} optimizer for scheduling.
\newblock {\em Constraints}, 23(2):210--250, 2018.
\newblock \href {https://doi.org/10.1007/s10601-018-9281-x} {\path{doi:10.1007/s10601-018-9281-x}}.

\bibitem{grat}
Peter Lammich.
\newblock Efficient verified {(UN)SAT} certificate checking.
\newblock {\em Journal of Automated Reasoning}, 64(3):513--532, 2020.
\newblock \href {https://doi.org/10.1007/s10817-019-09525-z} {\path{doi:10.1007/s10817-019-09525-z}}.

\bibitem{lam}
Peter Lammich.
\newblock Fast and verified {UNSAT} certificate checking.
\newblock In {\em Automated Reasoning ({IJCAR})}, volume 14739 of {\em Lecture Notes in Artificial Intelligence}, pages 439--457. Springer, 2024.
\newblock \href {https://doi.org/10.1007/978-3-031-63498-7_26} {\path{doi:10.1007/978-3-031-63498-7_26}}.

\bibitem{extended_nogoods}
Imko Marijnissen, Maarten Flippo, and Emir Demirovi\'{c}.
\newblock {From Literals to Atomic Constraints: Generalising Conflict-Driven Clause Learning for Constraint Programming}.
\newblock In Nicolas Beldiceanu, editor, {\em 32nd International Conference on Principles and Practice of Constraint Programming (CP 2026)}, volume 379 of {\em Leibniz International Proceedings in Informatics (LIPIcs)}, pages 42:1--42:21. Schloss Dagstuhl -- Leibniz-Zentrum f{\"u}r Informatik, 2026.
\newblock \href {https://doi.org/10.4230/LIPIcs.CP.2026.42} {\path{doi:10.4230/LIPIcs.CP.2026.42}}.

\bibitem{CDCL}
Jo{\~a}o~P. Marques-Silva and Karem~A. Sakallah.
\newblock {GRASP}: A search algorithm for propositional satisfiability.
\newblock {\em IEEE Transactions on Computers}, 48(5):506--521, 1999.
\newblock \href {https://doi.org/10.1109/12.769433} {\path{doi:10.1109/12.769433}}.

\bibitem{mcilreeGlobal}
Matthew~J. McIlree.
\newblock {\em Pseudo-Boolean Proof Logging for Constraint Propagation Algorithms}.
\newblock PhD thesis, University of Glasgow, 2026.
\newblock URL: \url{https://theses.gla.ac.uk/86049/}.

\bibitem{mcilree2025certifying}
Matthew~J. McIlree and Ciaran McCreesh.
\newblock Certifying bounds propagation for integer multiplication constraints.
\newblock In {\em Proceedings of the AAAI Conference on Artificial Intelligence}, volume~39, pages 11309--11317, 2025.
\newblock \href {https://doi.org/10.1609/aaai.v39i11.33230} {\path{doi:10.1609/aaai.v39i11.33230}}.

\bibitem{mcilree2024circuit}
Matthew~J. McIlree, Ciaran McCreesh, and Jakob Nordstr{\"o}m.
\newblock Proof logging for the circuit constraint.
\newblock In {\em Integration of Constraint Programming, Artificial Intelligence, and Operations Research (CPAIOR)}, volume 14743 of {\em Lecture Notes in Computer Science}, pages 38--55. Springer, 2024.
\newblock \href {https://doi.org/10.1007/978-3-031-60599-4_3} {\path{doi:10.1007/978-3-031-60599-4_3}}.

\bibitem{flatzinc}
{MiniZinc Team}.
\newblock {FlatZinc} specification.
\newblock \url{https://docs.minizinc.dev/en/2.10.1/fzn-spec.html}.
\newblock MiniZinc 2.10.1.

\bibitem{minizinc}
Nicholas Nethercote, Peter~J. Stuckey, Ralph Becket, Sebastian Brand, Gregory~J. Duck, and Guido Tack.
\newblock {MiniZinc}: Towards a standard {CP} modelling language.
\newblock In {\em Principles and Practice of Constraint Programming ({CP})}, volume 4741 of {\em Lecture Notes in Computer Science}, pages 529--543. Springer, 2007.
\newblock \href {https://doi.org/10.1007/978-3-540-74970-7_38} {\path{doi:10.1007/978-3-540-74970-7_38}}.

\bibitem{niemetz2022murxla}
Aina Niemetz, Mathias Preiner, and Clark Barrett.
\newblock {Murxla}: A modular and highly extensible {API} fuzzer for {SMT} solvers.
\newblock In {\em Computer Aided Verification ({CAV})}, Lecture Notes in Computer Science, pages 92--106. Springer, 2022.
\newblock \href {https://doi.org/10.1007/978-3-031-13188-2_5} {\path{doi:10.1007/978-3-031-13188-2_5}}.

\bibitem{LCG}
Olga Ohrimenko, Peter~J. Stuckey, and Michael Codish.
\newblock Propagation via lazy clause generation.
\newblock {\em Constraints}, 14(3):357--391, 2009.
\newblock \href {https://doi.org/10.1007/s10601-008-9064-x} {\path{doi:10.1007/s10601-008-9064-x}}.

\bibitem{paxian2026maxsat}
Tobias Paxian and Armin Biere.
\newblock {MaxSAT} fuzzing and delta debugging.
\newblock {\em Journal of Artificial Intelligence Research}, 85, 2026.
\newblock \href {https://doi.org/10.1613/jair.1.19716} {\path{doi:10.1613/jair.1.19716}}.

\bibitem{ortools}
Laurent Perron and Fr{\'e}d{\'e}ric Didier.
\newblock {CP-SAT}.
\newblock Google OR-Tools, \url{https://developers.google.com/optimization/cp/cp_solver/}.

\bibitem{rebolaPardoBiere2018twoflavors}
Adri{\'a}n Rebola-Pardo and Armin Biere.
\newblock Two flavors of {DRAT}.
\newblock In {\em Proceedings of Pragmatics of {SAT} 2015 and 2018}, volume~59 of {\em EPiC Series in Computing}, pages 94--110. EasyChair, 2019.

\bibitem{cphandbook}
Francesca Rossi, Peter van Beek, and Toby Walsh, editors.
\newblock {\em Handbook of Constraint Programming}.
\newblock Elsevier, 2006.

\bibitem{saikaliMolecule2026}
David Saikali and Gilles Pesant.
\newblock Constrained molecule generation modelled using the grammar constraint.
\newblock In {\em Proceedings of the {AAAI} Conference on Artificial Intelligence}, volume~40, pages 14313--14321, 2026.
\newblock \href {https://doi.org/10.1609/aaai.v40i17.38446} {\path{doi:10.1609/aaai.v40i17.38446}}.

\bibitem{schulteStuckey2008}
Christian Schulte and Peter~J. Stuckey.
\newblock Efficient constraint propagation engines.
\newblock {\em ACM Transactions on Programming Languages and Systems}, 31(1):2:1--2:43, 2008.
\newblock \href {https://doi.org/10.1145/1452044.1452046} {\path{doi:10.1145/1452044.1452046}}.

\bibitem{views}
Christian Schulte and Guido Tack.
\newblock Views and iterators for generic constraint implementations.
\newblock In {\em Recent Advances in Constraints}, volume 3978 of {\em Lecture Notes in Computer Science}, pages 118--132. Springer, 2006.

\bibitem{skotaam2022creusat}
Sarek~H{\o}verstad Skot{\aa}m.
\newblock {CreuSAT}, using {Rust} and {Creusot} to create the world's fastest deductively verified {SAT} solver.
\newblock Master's thesis, University of Oslo, 2022.

\bibitem{minizinc_handbook}
Peter~J. Stuckey, Kim Marriott, and Guido Tack.
\newblock {\em The {MiniZinc} Handbook}.
\newblock Monash University, version 2.10.1 edition, 2026.
\newblock URL: \url{https://docs.minizinc.dev/en/2.10.1/index.html}.

\bibitem{cakelpr}
Yong~Kiam Tan, Marijn J.~H. Heule, and Magnus~O. Myreen.
\newblock {cake\_lpr}: Verified propagation redundancy checking in {CakeML}.
\newblock In {\em Tools and Algorithms for the Construction and Analysis of Systems ({TACAS})}, volume 12652 of {\em Lecture Notes in Computer Science}, pages 223--241. Springer, 2021.
\newblock \href {https://doi.org/10.1007/978-3-030-72013-1_12} {\path{doi:10.1007/978-3-030-72013-1_12}}.

\bibitem{viprCakeML}
Yong~Kiam Tan and Magnus~O. Myreen.
\newblock Formalisation of {VIPR} in {CakeML}.
\newblock \url{https://github.com/CakeML/cakeml/tree/master/examples/vipr}, 2024.

\bibitem{rocq-prover}
The Rocq~Development Team.
\newblock {The Rocq Prover}, April 2025.
\newblock \href {https://doi.org/10.5281/zenodo.15149629} {\path{doi:10.5281/zenodo.15149629}}.

\bibitem{vandenHoutenFermentation2026}
Kim van~den Houten, Eva Christopoulou, Esteban Freydell, David M.~J. Tax, and Mathijs de~Weerdt.
\newblock Constraint programming for scheduling a fermentation plant.
\newblock {\em Computers \& Chemical Engineering}, 213:109739, 2026.
\newblock \href {https://doi.org/10.1016/j.compchemeng.2026.109739} {\path{doi:10.1016/j.compchemeng.2026.109739}}.

\bibitem{vanroose2024mutational}
Wout Vanroose, Ignace Bleukx, Jo~Devriendt, Dimos Tsouros, H{\'e}l{\`e}ne Verhaeghe, and Tias Guns.
\newblock Mutational fuzz testing for constraint modeling systems.
\newblock In {\em 30th International Conference on Principles and Practice of Constraint Programming ({CP} 2024)}, volume 307 of {\em Leibniz International Proceedings in Informatics (LIPIcs)}, pages 29:1--29:25. Schloss Dagstuhl -- Leibniz-Zentrum f{\"u}r Informatik, 2024.
\newblock \href {https://doi.org/10.4230/LIPIcs.CP.2024.29} {\path{doi:10.4230/LIPIcs.CP.2024.29}}.

\bibitem{vekslerStrichman2010}
Michael Veksler and Ofer Strichman.
\newblock A proof-producing {CSP} solver.
\newblock In {\em Proceedings of the {AAAI} Conference on Artificial Intelligence}, volume~24, pages 204--209, 2010.
\newblock \href {https://doi.org/10.1609/aaai.v24i1.7543} {\path{doi:10.1609/aaai.v24i1.7543}}.

\bibitem{Wetzler2014-Other}
Nathan Wetzler, Marijn J.~H. Heule, and Warren~A. Hunt, Jr.
\newblock {DRAT-trim}: Efficient checking and trimming using expressive clausal proofs.
\newblock In {\em Theory and Applications of Satisfiability Testing ({SAT} 2014)}, Lecture Notes in Computer Science, pages 422--429. Springer, 2014.
\newblock \href {https://doi.org/10.1007/978-3-319-09284-3_31} {\path{doi:10.1007/978-3-319-09284-3_31}}.

\end{thebibliography}

\appendix
\newpage

\section{Appendix}

\subsection{DRCP vs. \croc{}}
\label{app:drcp}

We compare \croc{} with the verified DRCP checker~\cite{CP26drcp} on the techniques that DRCP supports, to justify reporting only \croc{} in our experiments.

Pumpkin wrote DRCP proofs, restricted to the techniques that DRCP supports, for the 2022--2026 MiniZinc Challenge instances, as in~\cite{CP26drcp}. We converted each proof to the \croc{} format, without removing any atomic constraints from the premises, and checked both versions on the same core with limits of 1 hour and 14\,GB. We compare the 61 proofs of optimality that DRCP verifies and that take at least 1\,s to check with either checker.

\begin{figure}[t]
  \centering
  \includegraphics[width=0.35\textwidth]{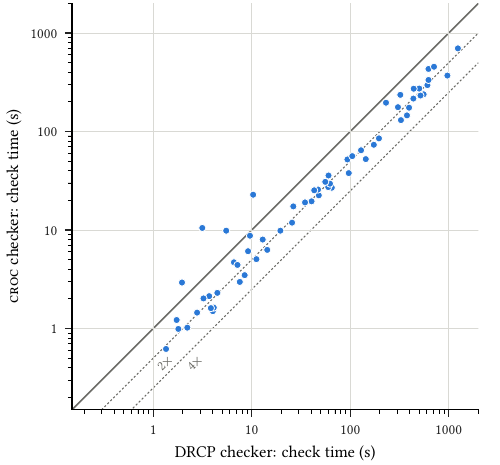}
  \caption{Check time per instance of the DRCP checker and of \croc{} on the same proofs, for the 61 proofs of optimality that DRCP verifies and that take at least 1\,s to check with either checker. Points below the solid line are instances that \croc{} checks faster; the dotted lines mark speed-ups of 2 and 4.}
  \label{fig:drcp}
\end{figure}

\Cref{fig:drcp} shows the results. \croc{} verifies all 61 proofs and takes 1.6 hours in total against 3 hours for DRCP, with a median speed-up of 1.92. \croc{} is slower on 4 instances, each of which it checks within 23\,s. These results justify using \croc{} in our experiments without referring to the DRCP checker.

\subsection{Huub}
\label{app:huub}

Huub reads FlatZinc in a JSON format, whereas our checker reads the standard text format. To avoid a second, trusted parser, the FlatZinc text file is the reference point: an untrusted script converts it to JSON, Huub solves the JSON model, and its proof refers to the original FlatZinc file. Since the checker verifies every proof against the text file, the conversion is not trusted: an error in it can only cause a proof to be rejected. A verified JSON reader would remove this step.

\subsection{PaPILO}
\label{app:papilo}

PaPILO reads MPS and OPB files, whereas our proofs refer to FlatZinc models. An untrusted script translates each instance into FlatZinc; PaPILO presolves the original instance, and its proof refers to the FlatZinc model, which the checker reads. Our guarantees therefore hold for the FlatZinc model; relating them to the original instance would require a formal semantics of MPS, a format without a formal definition. In our experiments, the checker verifies every step and every deletion. It can also compare the final state with the presolved problem (\cref{thm:main}), which we did not use, to stay faithful to~\cite{cpaior24-presolving} and to the CakePB pipeline we compare against.

The original work on certified presolving~\cite{cpaior24-presolving} checked the reductions that PaPILO reports, without a verified checker. For a fair comparison, we use the current VeriPB toolchain, in which proofs are elaborated and checked by the verified checker CakePB, and measure the time from the start of presolving to the verified result. Like that work, we log every reduction PaPILO reports and leave its behaviour unchanged.

PaPILO's proof-logging hooks report each reduction but not the evidence for it, so our proof writer searches for that evidence, repeating work that PaPILO has already done. This can be seen as a form of elaboration, and we consider this as part of the runtime. Hooks that pass this information on would speed up proof logging, for VeriPB as well, but this requires changing PaPILO, whereas our policy now was to leave solver behaviour and code unchanged apart from logging.

\subsection{The supporting definitions of \texttt{circuit} in Rocq}
\label{app:circuit}

The graph concepts and the successor graph that the definition of \texttt{circuit} in \cref{sec:exp-case-study} uses, as they appear in the specification.
Nodes and edges are numbered (records holding a natural number), and the field of a multigraph that states that the endpoints of every edge are nodes is left out.

\lstset{language=Rocq,basicstyle=\ttfamily\footnotesize,keywordstyle=\color{mznkeyword}\bfseries,
  commentstyle=\color{mzncomment}\itshape,columns=fullflexible,keepspaces=true,
  aboveskip=4pt,belowskip=4pt}

\begin{lstlisting}
Record Multigraph := {
  is_node : Node -> Prop;
  is_edge : Edge -> Prop;
  edge_source_node : Edge -> Node;
  edge_target_node : Edge -> Node;
  edge_endpoints_are_nodes : ... }.

Inductive Walk (graph : Multigraph) :
  forall (start_node : Node) (walk_edges : list Edge) (end_node : Node), Prop :=
  | walk_empty : forall node,
      is_node graph node ->
      Walk graph node nil node
  | walk_step : forall first_edge remaining_edges end_node,
      is_edge graph first_edge ->
      Walk graph (edge_target_node graph first_edge) remaining_edges end_node ->
      Walk graph (edge_source_node graph first_edge) (first_edge :: remaining_edges) end_node.

Definition is_cycle (graph : Multigraph) (walk_edges : list Edge) : Prop :=
  walk_edges <> nil
  /\ exists start_node, Walk graph start_node walk_edges start_node.

Definition is_simple_cycle (graph : Multigraph) (walk_edges : list Edge) : Prop :=
  is_cycle graph walk_edges
  /\ NoDup (map (edge_source_node graph) walk_edges).

Definition is_hamiltonian_cycle (graph : Multigraph) (walk_edges : list Edge) : Prop :=
  is_simple_cycle graph walk_edges
  /\ (forall node,
        is_node graph node ->
        exists edge, In edge walk_edges /\ edge_source_node graph edge = node).

Definition has_hamiltonian_cycle (graph : Multigraph) : Prop :=
  exists walk_edges, is_hamiltonian_cycle graph walk_edges.

(* Every node can reach every node. *)
Definition is_strongly_connected (graph : Multigraph) : Prop :=
  forall source_node target_node,
    is_node graph source_node ->
    is_node graph target_node ->
    exists walk_edges, Walk graph source_node walk_edges target_node.

Definition has_edge (graph : Multigraph) (source_node target_node : Node) : Prop :=
  exists edge,
    is_edge graph edge
    /\ edge_source_node graph edge = source_node
    /\ edge_target_node graph edge = target_node.
\end{lstlisting}

\begin{lstlisting}
(* Given a list [successors] of length n, the nodes and the edges are 1 to n,
   and edge i goes from node i to node successors[i]. *)
Definition is_successor_graph (graph : Multigraph) (successors : list nat) : Prop :=
  (forall node, is_node graph node <-> 1 <= node_index node <= length successors)
  /\ (forall edge, is_edge graph edge <-> 1 <= edge_index edge <= length successors)
  /\ (forall edge,
        is_edge graph edge ->
        edge_index edge = node_index (edge_source_node graph edge)
        /\ nth_from_one (edge_index edge) successors
           = Some (node_index (edge_target_node graph edge))).

\end{lstlisting}

The rule of \cref{sec:exp-case-study} uses the following helpers, stated over the domains of the proof system:

\begin{lstlisting}
(* [successor_graph] is a possible successor graph of [successor_expressions]:
   each successor lies in the domain of its expression. *)
Definition is_possible_successor_graph successor_graph successor_expressions domain_store :=
  exists successors,
    Forall2 (fun successor expression => is_in_domain (Z.of_nat successor) expression domain_store)
      successors successor_expressions
    /\ is_successor_graph successor_graph successors.

(* [graph] has the nodes 1..n and every edge of every possible successor graph. *)
Definition covers_domains graph successor_expressions domain_store :=
  (forall node, is_node graph node <-> 1 <= node_index node <= length successor_expressions)
  /\ (forall successor_graph source_node target_node,
        is_possible_successor_graph successor_graph successor_expressions domain_store ->
        has_edge successor_graph source_node target_node ->
        has_edge graph source_node target_node).
\end{lstlisting}

\subsection{The core of the specification}
\label{app:spec-core}

The core of the specification: variables, assignments, constraints and objectives, and the claims about them that the checker verifies (\texttt{core.v}); atomic constraints (\texttt{atomic.v}); and the integer expressions that constraints are stated over (\texttt{expression.v}). This is the Rocq code as it stands, without the import lines.

\begin{lstlisting}
Definition VariableName := string.

Definition Assignment := VariableName -> Z.

Definition Constraint := Assignment -> Prop.

(* A set of constraints, given by which constraints are its members. *)
Definition ConstraintSet := Constraint -> Prop.

Definition Objective := Assignment -> Z.

(* Note that the initial domains are constraints, not a separate concept *)
Definition satisfies_constraints
  (assignment : Assignment)
  (constraints : ConstraintSet) : Prop :=
  forall constraint,
    constraints constraint ->
    constraint assignment.

Definition has_no_feasible_assignment
  (constraints : ConstraintSet) : Prop :=
  forall assignment, ~ satisfies_constraints assignment constraints.

Definition is_lower_bound_on_objective
  (bound : Z)
  (constraints : ConstraintSet)
  (objective : Objective) : Prop :=
  forall assignment,
    satisfies_constraints assignment constraints ->
    bound <= objective assignment.

Definition is_upper_bound_on_objective
  (bound : Z)
  (constraints : ConstraintSet)
  (objective : Objective) : Prop :=
  forall assignment,
    satisfies_constraints assignment constraints ->
    objective assignment <= bound.

Definition minimises_objective_function
  (assignment : Assignment)
  (constraints : ConstraintSet)
  (objective : Objective) : Prop :=
  satisfies_constraints assignment constraints
  /\ is_lower_bound_on_objective (objective assignment) constraints objective.

Definition maximises_objective_function
  (assignment : Assignment)
  (constraints : ConstraintSet)
  (objective : Objective) : Prop :=
  satisfies_constraints assignment constraints
  /\ is_upper_bound_on_objective (objective assignment) constraints objective.

(* Two sets of constraints are equisatisfiable when either has a solution exactly when the
   other has one. *)
Definition are_equisatisfiable (first second : ConstraintSet) : Prop :=
  (exists assignment, satisfies_constraints assignment first)
  <-> (exists assignment, satisfies_constraints assignment second).

(* Two sets of constraints are equioptimal when minimising [objective] if every solution of
   either has a solution of the other whose objective value is at most its own: then they are
   equisatisfiable, a minimum of one is a minimum of the other, and one is unbounded below
   exactly when the other is. *)
Definition are_equioptimal_when_minimising
  (first second : ConstraintSet)
  (objective : Objective) : Prop :=
  (forall assignment,
     satisfies_constraints assignment first ->
     exists other,
       satisfies_constraints other second /\ objective other <= objective assignment)
  /\ (forall assignment,
        satisfies_constraints assignment second ->
        exists other,
          satisfies_constraints other first /\ objective other <= objective assignment).

Definition are_equioptimal_when_maximising
  (first second : ConstraintSet)
  (objective : Objective) : Prop :=
  (forall assignment,
     satisfies_constraints assignment first ->
     exists other,
       satisfies_constraints other second /\ objective assignment <= objective other)
  /\ (forall assignment,
        satisfies_constraints assignment second ->
        exists other,
          satisfies_constraints other first /\ objective assignment <= objective other).
\end{lstlisting}

\begin{lstlisting}
Inductive Comparator :=
| less_or_equal
| greater_or_equal
| equal_to
| not_equal_to.

(* An atomic constraint compares [variable] with [constant] by [comparator],
   for example [x <= 5]. *)
Record AtomicDescription :=
  {
    variable : VariableName;
    comparator : Comparator;
    constant : Z;
  }.

Definition compares (comparator : Comparator) (left right : Z) : Prop :=
  match comparator with
  | less_or_equal => left <= right
  | greater_or_equal => left >= right
  | equal_to => left = right
  | not_equal_to => left <> right
  end.

Definition compares_bool (comparator : Comparator) (left right : Z) : bool :=
  match comparator with
  | less_or_equal => left <=? right
  | greater_or_equal => right <=? left
  | equal_to => left =? right
  | not_equal_to => negb (left =? right)
  end.

Definition evaluate_atomic (c : AtomicDescription) (value : Z) : Prop :=
  compares c.(comparator) value c.(constant).

Definition evaluate_atomic_bool (c : AtomicDescription) (value : Z) : bool :=
  compares_bool c.(comparator) value c.(constant).

Definition atomic_constraint (c : AtomicDescription) (assignment : Assignment) : Prop :=
  evaluate_atomic c (assignment c.(variable)).
\end{lstlisting}

\begin{lstlisting}
(** An expression is a view of a variable, [scale * identifier + offset], a constant, or the
    weighted indicator of an atomic constraint, [scale * [condition] + offset]: [scale + offset]
    where the atomic constraint holds and [offset] where it fails. The indicator is what a
    boolean read as a number becomes once it is replaced by the atomic constraint it stands
    for. *)
Inductive BasicIntegerExpression :=
| integer_affine (scale : Z) (identifier : VariableName) (offset : Z)
| integer_constant (value : Z)
| integer_indicator (scale : Z) (condition : AtomicDescription) (offset : Z).

Definition evaluate (expression : BasicIntegerExpression) (assignment : Assignment) : Z :=
  match expression with
  | integer_affine scale identifier offset => scale * assignment identifier + offset
  | integer_constant value => value
  | integer_indicator scale condition offset =>
      if evaluate_atomic_bool condition (assignment condition.(variable))
      then scale + offset
      else offset
  end.
\end{lstlisting}

\subsection{The FlatZinc semantics of \texttt{cumulative}}
\label{app:fzn-cumulative}

Our FlatZinc semantics transcribes the reference definitions of the MiniZinc standard library line by line. As an example, the decomposition of \texttt{cumulative} by tasks, from MiniZinc~2.10.1's \texttt{fzn\_cumulative.mzn}, in Rocq (left) and in MiniZinc (right).

\noindent
\begin{minipage}[t]{0.49\textwidth}
\begin{lstlisting}[language=Rocq,basicstyle=\ttfamily\scriptsize]
Definition fzn_cumulative_task
  (s : MiniZincArray IntegerVariable)
  (d : MiniZincArray IntegerVariable)
  (r : MiniZincArray IntegerVariable)
  (b : Z) : Prop :=
  let Tasks : list Z :=
    where' (index_set s)
      (fun i => (ub r.[i] >? 0) && (ub d.[i] >? 0)) in
  forall' Tasks (fun j =>
    b >= sum' Tasks (fun i =>
      bool2int_function
        ((s.[i] <=? s.[j]) && (s.[j] <? s.[i] + d.[i]))
      * r.[i])).
\end{lstlisting}
\end{minipage}\hfill
\begin{minipage}[t]{0.49\textwidth}
\begin{lstlisting}[language=MiniZinc,basicstyle=\ttfamily\scriptsize,morekeywords={predicate,let,where,set}]
predicate fzn_cumulative_task(
  array [int] of var int: s,
  array [int] of var int: d,
  array [int] of var int: r,
  var int: b) =
  let { set of int: Tasks =
    {i | i in index_set(s)
       where ub(r[i]) > 0 /\ ub(d[i]) > 0}; } in
  forall (j in Tasks) (
    b >= sum (i in Tasks) (

      (s[i] <= s[j] /\ s[j] < s[i] + d[i])
      * r[i]));
\end{lstlisting}
\end{minipage}

\noindent MiniZinc's implicit conversion of a Boolean to an integer is written explicitly as \texttt{bool2int\_function}, and MiniZinc's functions such as \texttt{ub}, \texttt{index\_set} and comprehensions with \texttt{where} are defined in Rocq with the same names; both sides are reformatted so that their lines correspond, and Rocq's scope annotations are left out. Our specification of \texttt{cumulative} differs from this definition only without tasks, where MiniZinc's holds whatever the capacity and ours requires it to be at least 0; the lowering rejects such models.

\subsection{The FlatZinc semantics of \texttt{circuit}}
\label{app:fzn-circuit}

The decomposition of \texttt{circuit}, from MiniZinc~2.10.1's \texttt{fzn\_circuit.mzn}, in Rocq (left) and in MiniZinc (right). It differs from our specification of \texttt{circuit} (\cref{sec:exp-case-study}), which requires a Hamiltonian cycle in the successor graph. The two differ only for fewer than two nodes, where MiniZinc's holds without nodes and is false with one, and ours the reverse; the lowering rejects such models and is proved to preserve the meaning of all others.

\noindent
\begin{minipage}[t]{0.49\textwidth}
\begin{lstlisting}[language=Rocq,basicstyle=\ttfamily\scriptsize]
Definition fzn_circuit
  (xs : MiniZincArray Z) : Prop :=
  if length' xs =? 0 then True
  else
    let S : list Z := index_set xs in
    let l : Z := min S in
    let n : Z := card S in
    exists order : MiniZincArray Z,
      index_set order = S
      /\ forall' S (fun i => 1 <= order.[i] <= n)
      /\ all_different xs
      /\ all_different order
      /\ forall' S (fun i => xs.[i] <> i)
      /\ order.[l] = 1
      /\ forall' S (fun i =>
           In xs.[i] (index_set order)
           /\ order.[xs.[i]] =
              if order.[i] =? n then 1
              else order.[i] + 1).
\end{lstlisting}
\end{minipage}\hfill
\begin{minipage}[t]{0.49\textwidth}
\begin{lstlisting}[language=MiniZinc,basicstyle=\ttfamily\scriptsize,morekeywords={predicate,let,where,set,if,then,else,endif}]
predicate fzn_circuit(
  array [int] of var int: xs) =
  if length(xs) = 0 then true
  else
    let { set of int: S = index_set(xs);
          int: l = min(S);
          int: n = card(S);
          array [S] of var 1..n: order;
    } in

      all_different(xs) /\
      all_different(order) /\
      forall (i in S) (xs[i] != i) /\
      order[l] = 1 /\
      forall (i in S) (

        order[xs[i]] =
          if order[i] = n then 1
          else order[i] + 1 endif)
  endif;
\end{lstlisting}
\end{minipage}

\noindent The local variable \texttt{order} of MiniZinc's \texttt{let} is quantified existentially, with its index set and domain. An access \texttt{order[xs[i]]} outside the index set makes the constraint false in MiniZinc, which the transcription states explicitly with \texttt{In}.

\subsection{The steps of the concrete layer}
\label{app:steps}

The concrete layer has ten steps. Each is proved to satisfy one of the abstract properties (\cref{def:abstract_properties}), given in brackets. Some steps have several forms, each with its own justification; certificates name the form directly. Redundance and dominance generalise the redundance-based and dominance-based strengthening of VeriPB~\cite{BGMN23Dominance} from pseudo-Boolean constraints to integer variables and arbitrary constraints.
\begin{itemize}
  \item \emph{Nogood from inferences} [entailment]: adds a nogood derived from inferences, each justified by a conflict rule of a cited constraint, either as a resolution chain ending in a conflict or by reverse propagation from the nogood's negation.
  \item \emph{Hypercube linear resolution} [entailment]: adds a hypercube linear constraint derived from a premise by resolution and cutting-plane operations~\cite{CPAIOR26}.
  \item \emph{Case split} [entailment]: adds an equality between two Boolean variables, or an implied equality between two expressions, each derived by considering every case of the variables involved.
  \item \emph{Substitution} [entailment]: rewrites a constraint with the definition of a variable as an expression, e.g., a view (\cref{sec:concrete}).
  \item \emph{Deletion} [entailment]: deletes a constraint or the declarations of initial domains, with or without a justification that the remaining constraints imply it (only justified deletions preserve the outcome, \cref{thm:abstract}).
  \item \emph{Objective strengthening} [objective strengthening]: assumes an objective value better than a given bound, as branch-and-bound solvers do after finding a solution.
  \item \emph{Redundance} [redundance]: adds a nogood that may remove solutions, provided a witness, given as an affine map, maps each removed solution to one that satisfies all constraints, including the new one, and is no worse; this covers, e.g., the dual reductions of presolvers.
  \item \emph{Dominance} [dominance]: adds a constraint justified by a witness (similar to redundance), but the witness solution need only satisfy the core constraints, which start as the original constraints and which steps may only strengthen (\cref{sec:abstract}), and must strictly precede the removed solution in an order; this allows symmetry breaking and dominance reasoning that redundance cannot express. The constraint is a dominance nogood with an explicit witness, the lex-leader constraint of a variable symmetry, or the value precedence constraint of a value symmetry, whose witness is the symmetry itself.
  \item \emph{Parametrisation} [redundance]: adds the two variables of an equation as affine views of a fresh variable.
  \item \emph{Decomposition} [redundance]: adds the parts of a constraint under a decomposition scheme, possibly over fresh variables, e.g., \texttt{regular} into tables.
\end{itemize}

\end{document}